%% file: main.tex
\documentclass[11pt]{article}
\usepackage[T1]{fontenc}
\usepackage{lmodern,microtype,amsmath,amssymb,amsthm,mathtools,mathrsfs}
\usepackage{xcolor,enumitem,booktabs,listings,tikz,needspace,braket}
\usepackage{graphicx}
\usepackage[letterpaper, margin=1in]{geometry}
\usepackage{setspace}
\usepackage{aliascnt}
\usepackage[colorlinks=true,linkcolor=blue!45!black,citecolor=blue!45!black,urlcolor=blue!45!black]{hyperref}
\usepackage[capitalize]{cleveref}
\usepackage{bookmark}
\usepackage{booktabs,tabularx}
\usepackage[backend=bibtex, style=numeric, sorting=nyt]{biblatex}
\numberwithin{equation}{section}

\tikzset{
    bilabelled diagram/.style={
        every node/.style={font=\small},
        vertex/.style={circle,fill=black,inner sep=1.8pt}
    },
    graph edge/.style={draw=black,line width=.85pt},
    label wire/.style={densely dashed,line width=.7pt}
}

\newtheorem{theorem}{Theorem}[section]
\newaliascnt{proposition}{theorem}
\newtheorem{proposition}[proposition]{Proposition}
\aliascntresetthe{proposition}
\newaliascnt{lemma}{theorem}
\newtheorem{lemma}[lemma]{Lemma}
\aliascntresetthe{lemma}
\newaliascnt{corollary}{theorem}
\newtheorem{corollary}[corollary]{Corollary}
\aliascntresetthe{corollary}
\theoremstyle{definition}
\newaliascnt{definition}{theorem}
\newtheorem{definition}[definition]{Definition}
\aliascntresetthe{definition}
\newaliascnt{example}{theorem}

\aliascntresetthe{example}
\newaliascnt{question}{theorem}

\aliascntresetthe{question}
\theoremstyle{remark}
\newaliascnt{remark}{theorem}
\newtheorem{remark}[remark]{Remark}
\aliascntresetthe{remark}

\newcommand{\Bic}{\mathrm{Bic}}
\newcommand{\Qut}{\operatorname{Qut}}

\newcommand{\Hom}{\operatorname{hom}}
\newcommand{\soe}{\operatorname{soe}}

\newcommand{\Rep}{\mathrm{Rep}}
\newcommand{\Mor}{\mathrm{Mor}}
\newcommand{\abs}[1]{\left\lvert#1\right\rvert}
\newcommand{\STRING}{\mathsf{STRING}}
\newcommand{\pol}{\mathrm{Pol}}

\newcommand{\bbC}{\mathbb{C}}
\newcommand{\bbG}{\mathbb{G}}
\newcommand{\bbH}{\mathbb{H}}
\newcommand{\bbO}{\mathbb{O}}
\newcommand{\bbS}{\mathbb{S}}

\newcommand{\calA}{\mathcal{A}}
\newcommand{\calC}{\mathcal{C}}

\newcommand{\calG}{\mathcal{G}}
\newcommand{\calH}{\mathcal{H}}
\newcommand{\calI}{\mathcal{I}}
\newcommand{\calM}{\mathcal{M}}
\newcommand{\calP}{\mathcal{P}}
\newcommand{\calS}{\mathcal{S}}
\newcommand{\calZ}{\mathcal{Z}}

\newcommand{\Vars}{\mathsf{Vars}}
\newcommand{\FTwo}{\mathbb{Z}_2}

\newcommand{\RE}{\mathsf{RE}}
\newcommand{\coRE}{\mathsf{coRE}}

\DeclareMathOperator{\rel}{Rel}
\newcommand{\PVM}{\operatorname{PVM}}

\title{Oracularized Quantum Isomorphism and Homomorphism Counts from String Graphs}
\author{
    \begin{tabular}{cc}
        Prem Nigam Kar & Amin Karamlou \\
        \small\texttt{karpremnigam@gmail.com} &
        \small\texttt{a.karamlou@ucl.ac.uk}
        \\[1.5em]
        Nihil Shah & Peter Zeman \\
        \small\texttt{nihil.shah@cl.cam.ac.uk} &
        \small\texttt{peter.zeman@matfyz.cuni.cz}
    \end{tabular}
}
\date{\today}

\begin{document}

\maketitle

\begin{abstract}

Mančinska and Roberson showed that two finite graphs are quantum isomorphic in the commuting-operator framework if and only if they have equal homomorphism counts from every planar graph. We establish an analogous characterization for string graphs, the intersection graphs of curves in the plane. We study an oracularized variant of the graph isomorphism game, in which players may be queried about edges as well as vertices, and prove that two graphs admit a perfect commuting-operator strategy for this game if and only if they have equal homomorphism counts from every string graph. 

Our proof extends the quantum group-theoretic approach of Mančinska and Roberson, replacing Banica's quantum automorphism groups with Bichon's. We show that Bichon's additional commutation relations correspond to adjoining a single edge-swap generator to the category of planar bilabelled graphs, and that the unlabelled, loopless graphs in the resulting category are precisely the string graphs. We also show that oracularized quantum isomorphism is strictly weaker than classical isomorphism and strictly stronger than quantum isomorphism, both in the tensor-product and commuting operator frameworks.

Finally, we prove that oracularized quantum isomorphism is undecidable in both the finite-dimensional tensor-product and commuting-operator frameworks. Consequently, homomorphism indistinguishability over string graphs is undecidable.

    
\end{abstract}

\newpage

\tableofcontents

\newpage

\section{Introduction}

In 1967, Lov\'{a}sz \cite{lovasz1967operations} showed that two finite graphs $X$ and $Y$ are isomorphic if and only if
$$
\lvert \hom(Z, X) \rvert = \lvert \hom(Z, Y) \rvert \quad\text{for every finite graph }Z.
$$

This seminal result has been revisited in recent years, providing the starting point for a growing line of research on \emph{homomorphism indistinguishability} \cite{Seppelt2024homomorphism}. $X$ and $Y$ are said to be homomorphism indistinguishable over a a fixed class of finite graphs $\mathcal{F}$ if and only if 
$$
\lvert \hom(Z, X) \rvert = \lvert \hom(Z, Y) \rvert \quad\text{for every }Z \in \mathcal{F}.
$$
This defines an equivalence relation on finite graphs which we denote by $ \equiv_\mathcal{F}$. In this notation, Lovász’s theorem states that \(X\cong Y\) if and only if \(X\equiv_{\mathcal G}Y\), where \(\mathcal G\) is the class of all finite graphs. Restricting the test graphs to a subclass \(\mathcal F\subseteq\mathcal G\) yields an equivalence relation coarser than graph isomorphism. Remarkably, suitable choices of \(\mathcal F\) recover established relaxations of isomorphism arising in areas such as finite model theory \cite{dvorak2010recognising, dell2018lovasz, dawar2021lovasz, grohe2020counting, montacute2024pebble}, optimisation \cite{roberson2024lassere}, and quantum information \cite{MancinskaRoberson, kar2026npa, seppelt2026quantum}. A particularly relevant example for this work is the following theorem of Man\v{c}inska and Roberson:
\begin{theorem}[\cite{MancinskaRoberson}]
\label{thm:MR-planar}
    $X$ and $Y$ are quantum isomorphic in the commuting operator model if and only if they have the same number of homomorphisms from all planar graphs. 
\end{theorem}
Quantum isomorphism has its origin in the study of a non-local game in which two cooperating players try to convince a referee that \(X\) and \(Y\) are isomorphic graphs. Each receives a vertex from either graph and must respond with a vertex of the other. The players are not allowed to communicate. They win if the two resulting vertex correspondences preserve equality, adjacency, and non-adjacency. A perfect classical strategy exists precisely when $X$ and $Y$ are isomorphic. In a quantum strategy, the players share a quantum state and perform measurements to produce correlations that cannot necessarily be realized classically. Remarkably, quantum strategies can win the game perfectly even when $X$ and $Y$ are not isomorphic~\cite{AtseriasMancinksaEtAl}. Detecting quantum isomorphism is an undecidable problem, thus a corollary of theorem \ref{thm:MR-planar} is that homomorphism indistinguishability over planar graphs is also undecidable. 


\subsection{Contributions}

We study an oracularized version of the quantum isomorphism game, first studied in~\cite{Karamlou} for relational structures and in~\cite{chatznikolau} for hypergraphs, including multigraphs. In this version, players may be queried about edges as well as vertices. In response to an edge query, a player must supply an edge of the other graph, with the requirement that these answers are consistent with the corresponding vertex mappings. The term \emph{oracularized} is used by analogy with the constraint–variable oracularization of nonlocal games (see e.g. \cite[section~9]{ji2026mipre}), in which an oracle player answers a query involving several variables and the verifier checks consistency with another player's answer to an individual variable query. In our setting, edges play the role of constraints involving their endpoints. Like the ordinary isomorphism game, this game admits a perfect classical strategy if and only if the two graphs are isomorphic. Allowing quantum strategies gives rise to an isomorphism relaxation, which we call oracularized quantum isomorphism. Our main result is a variant of theorem \ref{thm:MR-planar} in which planar graphs are replaced by string graphs \cite{ehrlich1976intersection}. These are graphs whose vertices can be represented by curves in the plane, with two vertices adjacent precisely when their corresponding curves intersect.

\begin{theorem}
\label{thm:main-result-informal}
    Two graphs $X$ and $Y$ are oracularized quantum isomorphic in the commuting-operator model if and only if they have equal homomorphism counts from every string graph.
\end{theorem}

Cai and Young~\cite{caiyoung2024planar} extended Mančinska and Roberson's planar counting characterization to constraint functions, showing that compatible families of real-valued constraints are quantum isomorphic in the commuting-operator model if and only if they give equal partition functions on all corresponding planar \#CSP instances.

As in \cite{MancinskaRoberson}, our proof proceeds through quantum automorphism groups of graphs. A key ingredient in Mančinska and Roberson's characterization is the connection between ordinary quantum isomorphism and Banica's quantum automorphism groups stated in \cref{thm:ordinary-qiso-orbit-criterion}.

We establish an analogous connection between oracularized quantum isomorphism and Bichon's quantum automorphism groups \cite{bichon2003quantum}, which are obtained from Banica's by imposing additional commutation relations on the matrix coefficients of their fundamental representations.

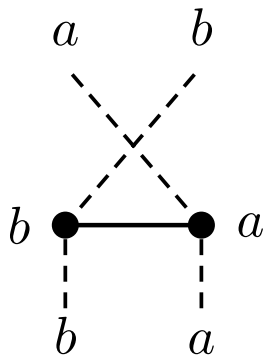
\begin{figure}[!ht]
    \centering
    \begin{tikzpicture}[bilabelled diagram]
        \draw[label wire] (-.45,0) node[anchor=base,yshift=-.3cm] {$b$} -- (-.45,.55) -- (.45,1.6) node[above] {$b$}
                          (.45,0) node[anchor=base,yshift=-.3cm] {$a$} -- (.45,.55) -- (-.45,1.6) node[above] {$a$};
        \draw[graph edge] (-.45,.55)--(.45,.55);
        \node[vertex,label=left:$b$] at (-.45,.55) {};
        \node[vertex,label=right:$a$] at (.45,.55) {};
    \end{tikzpicture}
    \caption{The edge-swap bilabelled graph $\boldsymbol{E}$. The dashed wires connect the input labels (bottom) and output labels (top) to their vertices. The solid line is the edge $ab$.}
    \label{fig:intro-edge-swap}
\end{figure}

We then give a combinatorial characterization of the intertwiner spaces of Bichon's quantum automorphism groups. Mančinska and Roberson showed that the intertwiner spaces of Banica's quantum automorphism groups are spanned by homomorphism matrices associated with planar bilabelled graphs. We show that Bichon's additional commutation relations correspond to adjoining a single edge-swap bilabelled graph (Figure~\ref{fig:intro-edge-swap}) to this category.

The appearance of string graphs has a natural geometric explanation, the edge-swap generator allows two strands in a planar diagram to cross, while recording an edge between the corresponding vertices. Such crossings are precisely the intersections permitted in a string representation. We prove that the unlabelled, loopless graphs generated by these operations are exactly the string graphs, completing our homomorphism-count characterization. We use this characterization to identify an explicit pair of graphs that are known to be quantum isomorphic in the non-oracularized tensor-product model, but are not oracularized quantum isomorphic even in the more general commuting-operator model.

Finally, we investigate the computational complexity of oracularized quantum isomorphism. We prove that deciding whether two finite graphs are oracularized quantum isomorphic is undecidable. Combined with our main theorem, this implies that homomorphism indistinguishability over string graphs is undecidable. We also show that, in contrast to the commuting-operator setting, finite-dimensional quantum isomorphism cannot be characterized by homomorphism counts over any recursively enumerable class of graphs, in either the ordinary or oracularized setting. 

As corollaries of our main results we are able to identify the following strict separations among the various relaxations of graph isomorphism considered in this work:

\[
\begin{array}{ccccc}
\cong
& \subsetneq
& \cong_q^{\mathrm{or}}
& \subsetneq
& \cong_{qc}^{\mathrm{or}}
\\[4pt]
&& \big\downarrow{\scriptstyle\subsetneq}
&& \big\downarrow{\scriptstyle\subsetneq}
\\[4pt]
&& \cong_q
& \subsetneq
& \cong_{qc}
\end{array}
\]

\begin{table}[h]
\centering
\small
\setlength{\tabcolsep}{4pt}
\renewcommand{\arraystretch}{1.25}
\begin{tabular}{@{}
  >{\raggedright\arraybackslash}p{.25\linewidth}
  >{\raggedright\arraybackslash}p{.20\linewidth}
  >{\raggedright\arraybackslash}p{.28\linewidth}
  >{\raggedright\arraybackslash}p{.19\linewidth}
@{}}
\toprule
Isomorphism relation
& Decision complexity
& Homomorphism counts
& Strictly coarser than \\
\midrule

Classical \(\cong\)
& Quasipolynomial time~\cite{babai2016quasipolynomial}
& All finite graphs~\cite{lovasz1967operations}
& --- \\

Oracularized tensor \(\cong_q^{or}\)
& Undecidable (Thm.~\ref{thm:undecidable})
& No $\RE$ test class (Cor.~\ref{cor:no-go-hom-counting})
& \(\cong\) (Cor.~\ref{cor:ora-qiso-iso-separation}~\ref{item:oc-q-from-loc}) \\

Oracularized commuting \(\cong_{qc}^{or}\)
& Undecidable (Thm.~\ref{thm:undecidable})
& String graphs (Thms.~\ref{thm:-count} and~\ref{thm:stringcategory})
& \(\cong_q^{or}\) (Cor.~\ref{cor:ora-qiso-iso-separation}~\ref{item:oc-q-from-qc}) \\

Non-oracularized tensor \(\cong_q\)
& Undecidable \cite[Cor.~6.5]{AtseriasMancinksaEtAl}
& No $\RE$ test class (Cor.~\ref{cor:no-go-hom-counting})
& \(\cong\) \cite[Thm.~6.4]{AtseriasMancinksaEtAl} \\

Non-oracularized commuting \(\cong_{qc}\)
& Undecidable \cite[Cor.~7.5]{AtseriasMancinksaEtAl}
& Planar graphs~\cite{MancinskaRoberson}
& \(\cong_q\) \cite[Cor.~7.4]{AtseriasMancinksaEtAl},
  \(\cong_{qc}^{or}\) (Cor.~\ref{cor:ora-qc-iso-from-qc-iso}) \\

\bottomrule
\end{tabular}
\caption{Complexity, homomorphism-count characterizations,
and separations of graph isomorphism relations.
Tensor strategies are finite-dimensional.
A test class \(\mathcal F\) characterizes a relation when
that relation is precisely \(\equiv_{\mathcal F}\).
$\RE$ means recursively enumerable.
Each entry in the final column is strictly finer than
the relation in its row; only the cited comparisons are listed.}
\label{tab:isomorphism-comparison}
\end{table}

Our results thus establish a parallel between the ordinary and oracularized settings across three perspectives: nonlocal games, quantum automorphism groups, and homomorphism indistinguishability. The passage from ordinary to oracularized quantum isomorphism corresponds to replacing Banica's quantum automorphism groups with Bichon's, and planar test graphs with string graphs.



\section{Preliminaries}

Throughout this paper, graphs are finite and simple and have at least one vertex unless stated otherwise. The underlying graphs of bilabelled graphs may have loops, and we allow the empty $(0,0)$-bilabelled graph as the tensor unit.

For a graph $X$, write $xx'\in E(X)$ when $x$ and $x'$ are adjacent, and let $A_X$ be its $0$--$1$ adjacency matrix. The relation
\[
    \rel_X(x,x')=\bigl(\mathbf{1}_{x=x'},(A_X)_{xx'}\bigr)
\]
records equality and adjacency.

\subsection{Nonlocal Games}

A two-player non-local game is specified by $G=(X_1,X_2,Y_1,Y_2,\pi,V)$, where the $X_i$ are finite nonempty input sets, the $Y_i$ are finite nonempty output sets, $\pi$ is a probability distribution on $X_1\times X_2$, and $V:X_1\times X_2\times Y_1\times Y_2\to\{0,1\}$ is the winning predicate. The game is played in one round.
\begin{enumerate}
\item The verifier samples a tuple $(x_1, x_2)$ in $X_1 \times X_2$ using $\pi$ and sends $x_i$ to player $i$.
\item Without communicating, each player responds with $y_i \in Y_i$.
\item The players win the game if $V(x_1, x_2, y_1, y_2) = 1$.
\end{enumerate}
The players may agree on a strategy before the game begins. A correlation $p(y_1,y_2\mid x_1,x_2)$ gives the conditional probability of their joint response $(y_1,y_2)$ on inputs $(x_1,x_2)$. With a full-support distribution $\pi$, a strategy is \emph{perfect} if and only if $p(y_1,y_2\mid x_1,x_2)=0$ whenever $V(x_1,x_2,y_1,y_2)=0$. We use this condition for perfect strategies in synchronous games.

A non-local game is said to be \emph{synchronous} if the players have the same input set \(X_1=X_2=X\) and output set \(Y_1=Y_2=Y\), and the winning predicate satisfies
\[
V(x,x,y,y')=0 \qquad \text{whenever } y\neq y'.
\]
In other words, in order to win, the players must give the same answer whenever they receive the same question. For games with common input and output sets, the game is \emph{cosynchronous} if
\[
V(x,x',y,y)=0 \qquad \text{whenever } x\neq x'.
\]
Thus, distinct questions must receive distinct answers. A game is \emph{bisynchronous} if it is both synchronous and cosynchronous. Equivalently, its winning predicate satisfies
\[
V(x,x',y,y')=1 \implies (x=x' \iff y=y').
\]
For games with common input and output sets, we abbreviate the game data to $G=(X,Y,V)$.

\subsubsection*{Strategies}

We are interested in classical and quantum strategies for non-local games. Quantum theory allows for several alternative mathematical models for strategies, which are known to give rise to genuinely different classes of correlations. In this work we focus on two of the most widely studied models: the commuting operator model, and the tensor product model. The strategy classes we are interested in are thus the following:

\begin{enumerate}
\item A \emph{deterministic classical ($loc$) strategy} $S_{loc}=(f_1,f_2)$
consists of functions $f_i:X_i\to Y_i$ for $i\in\{1,2\}$,
which determine each player's answer from their input. Thus,
\[
p(y_1,y_2\mid x_1,x_2)=
\begin{cases}
1 & \text{if } y_1=f_1(x_1) \text{ and } y_2=f_2(x_2),\\
0 & \text{otherwise}.
\end{cases}
\]

\item A \emph{tensor-product ($q$) strategy} $S_q=(\psi,P_1,P_2)$
consists of a shared unit vector
$\psi\in\calH_1\otimes\calH_2$, where $\calH_1$ and
$\calH_2$ are finite-dimensional complex Hilbert spaces,
and families of PVMs
$P_i(x_i)\in\PVM(\calH_i,Y_i)$ for $x_i\in X_i$.
The resulting correlation is
\[
p(y_1,y_2\mid x_1,x_2)
=\langle\psi,
(P_1(x_1)(y_1)\otimes P_2(x_2)(y_2))\psi\rangle.
\]

\item A \emph{quantum approximate ($qa$) strategy} is a correlation $p$ in the $ l_1$-closure of the correlations arising from tensor-product strategies.

\item A \emph{commuting-operator (qc) strategy}
$S_{qc}=(\psi,P_1,P_2)$ consists of a shared unit vector
$\psi\in\calH$, where $\calH$ is a possibly
infinite-dimensional complex Hilbert space, and families
of PVMs $P_i(x_i)\in\PVM(\calH,Y_i)$ for $x_i\in X_i$.
The measurement operators of the two players are required
to commute, i.e.,
\[
[P_1(x_1)(y_1),P_2(x_2)(y_2)]=0
\]
for all $x_i\in X_i$ and $y_i\in Y_i$.
The resulting correlation is
\[
p(y_1,y_2\mid x_1,x_2)
=\langle\psi,
P_1(x_1)(y_1)P_2(x_2)(y_2)\psi\rangle.
\]
\end{enumerate}

\begin{remark}
We could consider probabilistic classical strategies where players are allowed to use shared randomness. However, a simple convexity argument shows that whenever a probabilistic perfect strategy exists a deterministic perfect strategy must also exist. A similar remark applies to the usage of POVM measurements \cite{harris2025games}.
\end{remark}

\subsubsection*{Game Algebras}

We now recall the universal $*$-algebra associated with a
synchronous non-local game \cite{harris2025games}.

\begin{definition}
Let $G=(X,Y,V)$ be a synchronous non-local game.
The \emph{game algebra} $\calA(G)$ is the universal
unital complex $*$-algebra generated by
$\{p_{xy}\}_{x\in X,y\in Y}$ subject to the relations
\begin{enumerate}[label=\roman*.]
    \item $p_{xy}=p_{xy}^*=p_{xy}^2$ for all
    $x\in X$ and $y\in Y$;
    \item $\displaystyle\sum_{y\in Y}p_{xy}=1$
    for every $x\in X$;
    \item $p_{xy}p_{x'y'}=0$ whenever
    $V(x,x',y,y')=0$.
\end{enumerate}
\end{definition}

Here, universality means that any family of elements in
a unital $*$-algebra satisfying these relations induces
a unique unital $*$-homomorphism from $\calA(G)$
mapping the generators to those elements. The universal presentation may give the zero algebra. Perfect
strategies for a synchronous game can be characterized
in terms of its representations.

\begin{theorem}[{\cite[Theorem 2.1]{brannan2020bigalois}}]\label{thm:game-algebra-strategies}
Let $G=(X,Y,V)$ be a synchronous non-local game.
Then the following hold:
\begin{enumerate}
    \item $G$ admits a perfect $loc$-strategy if and only if there exists a unital $*$-homomorphism $\calA(G)\to\bbC$.

    \item $G$ admits a perfect $q$-strategy if and
    only if there exists a unital $*$-homomorphism
    $\calA(G)\to M_d(\bbC)$ for some $d\geq 1$.

    \item $G$ admits a perfect $qa$-strategy if and only if $\calA(G)$ admits a unital $*$-homomorphism to a tracial ultrapower of the hyperfinite II$_1$ factor $\mathcal{R}$ with respect to a non-principal ultrafilter on $\mathbb{N}$.

    \item $G$ admits a perfect $qc$-strategy if and
    only if $\calA(G)$ has a unital $*$-homomorphism into a unital $C^*$-algebra admitting a tracial state.
\end{enumerate}
\end{theorem}

Let $G=(X,Y,V)$ be bisynchronous with $\abs{X}=\abs{Y}$. For each $y\in Y$, cosynchronicity makes the projections $p_{xy}$ pairwise orthogonal as $x$ varies. Thus $q_y=1-\sum_{x\in X}p_{xy}$ is a projection. The row-sum relations give
\[
    \sum_{y\in Y}q_y=(\abs{Y}-\abs{X})1=0.
\]
Under any unital $*$-homomorphism into a $C^*$-algebra, the images of the $q_y$ are positive and sum to zero, so each image is zero. Every homomorphism in \cref{thm:game-algebra-strategies} therefore factors through the quotient that imposes $\sum_{x\in X}p_{xy}=1$ for each $y\in Y$.
Hence, for bisynchronous games $G = (X, Y, V)$, with $\abs{X} = \abs{Y}$, we take $\calA$ to be the universal $\ast$-algebra generated by $\{p_{xy}\}_{x\in X, y \in Y}$ subject to:
\begin{enumerate}
    \item $p_{xy} = p_{xy}^* = p_{xy}^2$ for all $x\in X$ and $y \in Y$;
    \item $\sum_{x'\in X} p_{x'y} = \sum_{y'\in Y} p_{xy'} = 1$ for all $x\in X$ and $y \in Y$. 
    \item $p_{xy}p_{x'y'} = 0$ for $x,x'\in X$ and $y,y'\in Y$ such that $V(x,x',y,y')=0$. 
\end{enumerate}

\subsubsection*{Graph Isomorphism Game}

We now recall the (non-oracularized) graph isomorphism game \cite{AtseriasMancinksaEtAl}. Our presentation differs slightly from the usual formulation in which players may receive vertices from either graph.
Instead, we consider the equivalent formulation in which the questions are drawn from $X$ and the answers from $Y$. The two formulations give the same game algebra~\cite[Remark 2.4 and 2.5]{brannan2020bigalois}. The one-sided formulation facilitates comparison with the oracularized variant introduced in the next section.

\begin{definition}
Let $X$ and $Y$ be graphs with
$|V(X)|=|V(Y)|$. The \emph{$X,Y$-graph isomorphism game},
denoted $G(X,Y)$, is the bisynchronous non-local game
with input set $V(X)$ and output set $V(Y)$, played as follows:
\begin{enumerate}
    \item The verifier sends vertices $x,x'\in V(X)$
    to Alice and Bob respectively.
    \item Alice and Bob respond with vertices
    $y,y'\in V(Y)$ respectively.
    \item The players win if $\rel_X(x,x')=\rel_Y(y,y')$.
\end{enumerate}
\end{definition}

For $t\in\{loc,q,qa,qc\}$, we write $X\cong_t Y$ if
$G(X,Y)$ admits a perfect $t$-strategy.
In a perfect deterministic strategy, synchronicity forces the two response functions to agree, and the winning predicate makes their common function injective and preserves adjacency in both directions. Equal graph orders make that function an isomorphism. Conversely, an isomorphism gives a perfect deterministic strategy, so $X\cong_{loc}Y$ if and only if $X\cong Y$.
We declare two empty graphs $t$-isomorphic in every model. Graphs of unequal orders are never $t$-isomorphic.

The game algebra $\calA(G(X,Y))$
is generated by projections
$\{p_{xy}\}_{x\in V(X),\,y\in V(Y)}$ satisfying
\begin{align*}
\sum_{y\in V(Y)}p_{xy}&=1
    &&\text{for all }x\in V(X),\\
\sum_{x\in V(X)}p_{xy}&=1
    &&\text{for all }y\in V(Y),\\
p_{xy}p_{x'y'}&=0
    &&\text{whenever }
    \rel_X(x,x')\neq\rel_Y(y,y').
\end{align*}

Given that the first two conditions hold, i.e., if the matrix $P = [p_{xy}]_{x\in V(X), y\in V(Y)}$ is a \emph{magic unitary}, the third condition can be equivalently written as $A_X P = P A_Y$. 

\subsection{Compact Quantum Groups}

A \emph{compact quantum group} $\bbG$ is a pair $(C(\bbG),\Delta)$, where $C(\bbG)$ is a unital $C^*$-algebra and the \emph{comultiplication}
$\Delta:C(\bbG)\to C(\bbG)\otimes C(\bbG)$ is a unital $*$-homomorphism such that:
\begin{enumerate}[label=\roman*.]
    \item $\Delta$ is \emph{coassociative}, meaning that $(\mathrm{id}\otimes\Delta)\circ\Delta=(\Delta\otimes\mathrm{id})\circ\Delta$.
    \item $\Delta$ satisfies the \emph{cancellation property}, meaning that the linear spans of $\Delta(C(\bbG))(C(\bbG)\otimes 1)$ and $\Delta(C(\bbG))(1\otimes C(\bbG))$ are norm-dense in $C(\bbG)\otimes C(\bbG)$.
\end{enumerate}

Every compact quantum group $\bbG$ has a unique \emph{Haar state} $h$ on $C(\bbG)$, characterized by two-sided convolution invariance~\cite[Theorem 1.2.1]{neshveyev2013compact}. Thus $\omega*h=h*\omega=\omega(1)h$ for every bounded linear functional $\omega$ on $C(\bbG)$, where $\varphi*\psi=(\varphi\otimes\psi)\circ\Delta$.

Given a compact group $G$, $(C(G), \Delta)$ forms a compact quantum group, where $\Delta: C(G) \to C(G) \otimes C(G) \cong C(G \times G)$ is given by $\Delta(f)(g,h) = f(gh)$ for $g,h \in G$. In fact, any compact quantum group group with a commutative $C^*$-algebra is of this form. The following result allows us to generate several non-trivial examples of compact quantum groups:

\begin{proposition}[{\cite[Proposition 1.1.4]{neshveyev2013compact}}]
    Let $C(\mathbb{G})$ be the universal unital $C^*$-algebra generated by elements $\{u_{ij}\}_{1 \leq i,j \leq n}$, such that the matrices $[u_{ij}]$ and $[u_{ij}^*]$ are invertible in $M_n(C(\mathbb{G}))$, and $\Delta: C(\mathbb{G}) \to C(\mathbb{G}) \otimes C(\mathbb{G})$ is a unital $\ast$-homomorphism such that
    $$\Delta(u_{ij}) = \sum_{k} u_{ik} \otimes u_{kj}.$$
    Then, $\bbG = (C(\mathbb{G}), \Delta)$ is a compact quantum group. 
\end{proposition}

Compact quantum groups of the above form are known as \emph{compact matrix quantum groups} (CMQG) and the matrix $u$ is known as the \emph{fundamental representation} of $\bbG$. Since the comultiplication of a CMQG is determined by its fundamental representation, we sometimes denote a compact quantum group $\bbG$ as $\bbG = (C(\bbG), u)$. The following examples are the most important to us:

\begin{definition}
    For $n\geq 1$, let $C(\bbO_n^+)$ be the universal unital $C^*$-algebra generated by the entries of a matrix $u=[u_{ij}]_{i,j\in[n]}$ satisfying
    \begin{enumerate}[label=\roman*.]
        \item $u_{ij}=u_{ij}^*$ for all $i,j\in[n]$.
        \item $\sum_{k\in[n]}u_{ik}u_{jk}=\sum_{k\in[n]}u_{ki}u_{kj}=\delta_{ij}1$ for all $i,j\in[n]$.
    \end{enumerate}
    With comultiplication $\Delta(u_{ij})=\sum_{k\in[n]}u_{ik}\otimes u_{kj}$, this defines the \emph{free orthogonal quantum group} $\bbO_n^+$. The relations say that $u$ is unitary with self-adjoint entries, or equivalently that it is orthogonal.
\end{definition}

\begin{definition}
    For $n\geq 1$, let $C(\bbS_n^+)$ be the universal unital $C^*$-algebra generated by the entries of a matrix $u=[u_{ij}]_{i,j\in[n]}$ satisfying
    \begin{enumerate}[label=\roman*.]
        \item $u_{ij}=u_{ij}^*=u_{ij}^2$ for all $i,j\in[n]$.
        \item $\sum_{j'\in[n]}u_{ij'}=\sum_{i'\in[n]}u_{i'j}=1$ for all $i,j\in[n]$.
    \end{enumerate}
    With the same comultiplication formula, this defines the \emph{quantum permutation group} $\bbS_n^+$. A matrix over a unital $C^*$-algebra satisfying these relations is called a \emph{magic unitary}, or a \emph{quantum permutation matrix}.
\end{definition}

A compact quantum group $\bbH=(C(\bbH),\Delta_{\bbH})$ is a \emph{quantum subgroup} of $\bbG=(C(\bbG),\Delta_{\bbG})$, written $\bbH\subseteq\bbG$, if there is a surjective unital $*$-homomorphism $q:C(\bbG)\to C(\bbH)$ with $\Delta_{\bbH}\circ q=(q\otimes q)\circ\Delta_{\bbG}$.
With the indicated fundamental representations, subgroups of $\bbS_n^+$ are called \emph{quantum permutation groups}, and subgroups of $\bbO_n^+$ are called \emph{orthogonal compact matrix quantum groups}. By the universal properties, these are exactly the compact matrix quantum groups with a magic unitary or an orthogonal fundamental representation, respectively. In particular, $\bbS_n^+\subseteq\bbO_n^+$.

\subsubsection*{Quantum Automorphism Groups of Graphs}

Banica and Bichon defined two quantum automorphism groups of a finite graph $X$~\cite{banica2005quantum,bichon2003quantum}. In Banica's definition, $C(\Qut(X))$ is the universal unital $C^*$-algebra generated by $\{p_{xy}\}_{x,y\in V(X)}$ subject to the following relations.
\begin{enumerate}
    \item[1.] Each $p_{xy}$ is a projection.
    \item[2.] Every row and column of $p=[p_{xy}]_{x,y\in V(X)}$ sums to $1$, so $p$ is a magic unitary.
    \item[3.] $A_Xp=pA_X$.
\end{enumerate}

By the matrix formulation of the graph isomorphism relations with $Y=X$, a magic unitary $p$ satisfies relation 3 if and only if
\begin{enumerate}
    \item[3$^*$.] $p_{xy}p_{x'y'}=0$ whenever $\rel_X(x,x')\neq\rel_X(y,y')$.
\end{enumerate}
In Bichon's definition, $C(\Qut_\Bic(X))$ is the quotient of $C(\Qut(X))$ by the closed two-sided ideal imposing the additional relation
\begin{enumerate}
    \item[4.] $p_{xy}p_{x'y'}=p_{x'y'}p_{xy}$ whenever $xx',yy'\in E(X)$.
\end{enumerate}
For both quantum groups the comultiplication is determined by
\[
    \Delta(p_{xy})=\sum_{z\in V(X)}p_{xz}\otimes p_{zy}.
\]
In particular, $\Qut_\Bic(X)\subseteq\Qut(X)\subseteq\bbS_{\abs{V(X)}}^+$. It should be noted that in general for a graph $X$, $\Qut(X)$ and $\Qut_{Bic}(X)$ define distinct quantum groups. Indeed, one can show that $\Qut_{Bic}(K_n) = \bbS_n$, so that $\bbS_n = \Qut_{Bic}(K_n) \not \cong \Qut(K_n) = \bbS_n^+$ for $n\geq 4$.

For either group, vertices $x,y\in V(X)$ lie in the same \emph{quantum orbit} if and only if $p_{xy}\ne 0$ in its fundamental representation~\cite[Section~3]{lupini2020nonlocal}.

\begin{theorem}[{\cite[Theorem~4.5]{lupini2020nonlocal}}]\label{thm:ordinary-qiso-orbit-criterion}
    Let $X$ and $Y$ be connected graphs. Then $X\cong_{qc}Y$ if and only if some $x\in V(X)$ and $y\in V(Y)$ lie in the same quantum orbit of $\Qut(X\sqcup Y)$.
\end{theorem}

\subsubsection*{Representation Categories of Compact Matrix Quantum Groups}

A \emph{finite-dimensional unitary representation} of a compact quantum group $\bbG$ on a finite-dimensional Hilbert space $\calH$ is a unitary $u\in B(\calH)\otimes C(\bbG)$ such that $(\mathrm{id}\otimes\Delta)(u)=u_{12}u_{13}$ in leg notation. Fixing an orthonormal basis of $\calH$ and writing $u=[u_{ij}]_{i,j\in[n]}$, this condition reads $\Delta(u_{ij})=\sum_{k\in[n]}u_{ik}\otimes u_{kj}$. The tensor product of representations $u$ and $v$ on $\calH_u$ and $\calH_v$ is the representation $u_{13}v_{23}$ on $\calH_u\otimes\calH_v$. We write $u^{\otimes k}$ for the $k$th tensor power, with $u^{\otimes 0}$ the trivial representation on $\bbC$.

An \emph{intertwiner} from $u$ to $v$ is a linear map $T:\calH_u\to\calH_v$ satisfying $(T\otimes 1)u=v(T\otimes 1)$. Write $\Mor(u,v)$ for the space of these intertwiners. The finite-dimensional unitary representations and their intertwiners form the representation category $\Rep(\bbG)$. For an orthogonal compact matrix quantum group, its representation category is generated by the fundamental representation under tensor products, direct sums, subrepresentations, and unitary equivalence.

\begin{theorem}[{\cite[Theorem 1.3.7]{neshveyev2013compact}
  and \cite[Theorem 1.2]{woronowicz1988tannaka}}]
    Let $\bbG=(C(\bbG),u)$ be an orthogonal compact matrix quantum group. Then the following hold.
    \begin{enumerate}
        \item Every finite-dimensional unitary representation of $\bbG$ is unitarily equivalent to a direct sum of irreducible unitary representations of $\bbG$.
        \item Every irreducible finite-dimensional unitary representation of $\bbG$ is unitarily equivalent to a direct summand of $u^{\otimes k}$ for some $k\geq 0$.
    \end{enumerate}
\end{theorem}

Let $\Rep_0(\bbG)$ denote the full subcategory of $\Rep(\bbG)$ on the tensor powers of $u$. Both categories are rigid monoidal $*$-categories. For $n\geq 1$, put $H_k=(\bbC^n)^{\otimes k}$ for $k\geq 0$, with $H_0=\bbC$. In the following definition the target index comes first. A \emph{concrete tensor category with duals} on $\bbC^n$ is a family of complex vector spaces $\calC(l,k)\subseteq B(H_k,H_l)$, for $k,l\geq 0$, satisfying the following conditions.
\begin{enumerate}
    \item If $T\in\calC(l,k)$ and $T'\in\calC(l',k')$, then $T\otimes T'\in\calC(l+l',k+k')$.
    \item If $T\in\calC(l,k)$ and $T'\in\calC(k,r)$, then $TT'=T\circ T'\in\calC(l,r)$.
    \item If $T\in\calC(l,k)$, then $T^*\in\calC(k,l)$.
    \item $I_{\bbC^n}\in\calC(1,1)$.
    \item $\xi\in\calC(2,0)$, where $\xi:\bbC\to H_2$ sends $1$ to $\sum_{i\in[n]}e_i\otimes e_i$ and $(e_i)_{i\in[n]}$ is the standard basis of $\bbC^n$.
\end{enumerate}

For $\Rep_0(\bbG)$, the spaces $\Mor(u^{\otimes k},u^{\otimes l})$ satisfy these axioms. The last condition follows from $uu^{\mathsf T}=I$, which makes $\xi$ an intertwiner from the trivial representation to $u^{\otimes 2}$.

\begin{theorem}[{\cite[Theorem 1.3 and Proposition 2.7]{woronowicz1988tannaka}}]\label{thm:woronowicz-tannaka-krein}
    Let $\calC$ be a concrete tensor category with duals on $\bbC^n$. There is an orthogonal compact matrix quantum group $\bbG=(C(\bbG),u)$ with
    \[
        \Mor(u^{\otimes k},u^{\otimes l})=\calC(l,k)\qquad(k,l\geq 0).
    \]
    It is uniquely determined up to an isomorphism preserving $u$ when $C(\bbG)$ is taken to be the universal unital $C^*$-algebra generated by the entries of an orthogonal matrix $u$ subject to the intertwiner relations
    \[
        (T\otimes 1)u^{\otimes k}=u^{\otimes l}(T\otimes 1)
        \qquad(T\in\calC(l,k),\ k,l\geq 0).
    \]
\end{theorem}

We call this construction \emph{Woronowicz--Tannaka--Krein reconstruction}.

\subsubsection*{Dense Hopf-$*$ Algebra of Matrix Elements}

Every compact quantum group $\bbG$ has a norm-dense Hopf $*$-subalgebra $\pol[\bbG]\subseteq C(\bbG)$ spanned by the matrix elements of its finite-dimensional unitary representations. For a compact matrix quantum group with fundamental representation $u=[u_{ij}]$, this is the unital $*$-algebra generated by the entries $u_{ij}$, or equivalently the universal unital $*$-algebra on these entries subject to their defining algebraic relations. For the Hopf $*$-algebra structure and further details, see~\cite[Sections 1.6 and 1.7]{neshveyev2013compact}.

\subsection{Bilabelled Graphs and Homomorphism Tensors}\label{sec:bilabelled-graphs}

An \emph{$(l,k)$-bilabelled graph} is a tuple $\boldsymbol{F}=(F,\boldsymbol{u},\boldsymbol{v})$, where $F$ is a graph, $\boldsymbol{u}\in V(F)^l$ is the tuple of \emph{output labels}, and $\boldsymbol{v}\in V(F)^k$ is the tuple of \emph{input labels}~\cite[full version, Definition~3.1]{MancinskaRoberson}. Here $l,k\geq 0$, and $V(F)^0=\{()\}$. We denote the family of all bilabelled graphs by $\calG$ and the set of $(l,k)$-bilabelled graphs by $\calG(l,k)$.

\begin{figure}[htbp]
    \centering
    \begin{tikzpicture}[bilabelled diagram]
        \node[vertex,label=left:$a$]  (a) at (0,.6) {};
        \node[vertex,label=left:$b$]  (b) at (0,-.6) {};
        \node[vertex,label=right:$c$] (c) at (1.3,0) {};
        \draw[graph edge] (a)--(b)--(c)--(a);
        \draw[label wire] (0,-1.15) node[below] {$b$} -- (b);
        \draw[label wire] (a) -- (0,1.15) node[above] {$a$};
        \draw[label wire] (1.3,-1.15) node[below] {$c$} -- (c)
                          (c) -- (1.3,1.15) node[above] {$c$};
    \end{tikzpicture}
    \caption{The bilabelled graph $\boldsymbol{F}=(K_3,(a,c),(b,c))$. The vertex $c$ is both an input and an output.}
    \label{fig:bilabelled_graph}
\end{figure}
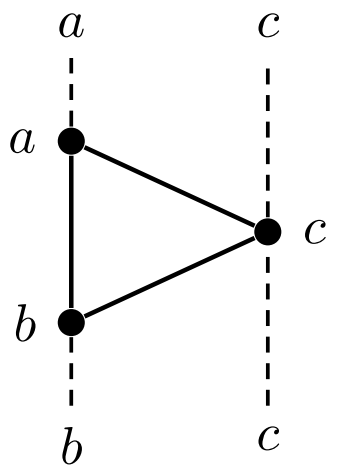

We read diagrams from bottom to top, with inputs along the bottom and outputs along the top.
Each tuple is ordered from left to right.
Dots represent vertices, solid lines represent edges, and dashed wires connect boundary positions to their labelled vertices.
Repeated labels refer to the same vertex, as in Figure~\ref{fig:bilabelled_graph}.
Crossings of wires are not vertices.

Given an $( l,k)$-bilabelled graph $\boldsymbol{F}=(F,\boldsymbol{u},\boldsymbol{v})$ and a graph $X$, the \emph{homomorphism tensor} $\boldsymbol{F}_X$ has rows indexed by $\boldsymbol{x}\in V(X)^ l$ and columns indexed by $\boldsymbol{y}\in V(X)^k$. Its entries are
\begin{align*}
    \boldsymbol{F}_X(\boldsymbol{x},\boldsymbol{y}) = \abs{\{\pi\in\Hom(F,X)\mid \pi(\boldsymbol{u})=\boldsymbol{x},\ \pi(\boldsymbol{v})=\boldsymbol{y}\}},
\end{align*}
where $\pi$ acts componentwise on each label tuple.

For example, let $a,b$ be the vertices of $K_2$. The \emph{adjacency graph} $\boldsymbol{A}=(K_2,(a),(b))$ has output $a$ and input $b$. For any graph $X$ we have
\begin{align*}
    \boldsymbol{A}_X(x,y) & = \begin{cases}
        1 \text{ if } xy \in E(X)\\
        0 \text{ otherwise.}
    \end{cases} 
\end{align*}
In other words, $\boldsymbol{A}_X$ is precisely the adjacency matrix of $X$. For an $( l,k)$-bilabelled graph $\boldsymbol{F} = (F, \boldsymbol{u}, \boldsymbol{v})$, write $\soe(\boldsymbol{F}) \coloneqq F$ for the underlying unlabelled graph of $\boldsymbol{F}$. Then, it is evident that $\abs{\hom(F,X)} = \soe(\boldsymbol{F}_X)$, where $\soe$ denotes the sum of elements of a matrix. We now introduce some operations on bilabelled graphs:
\begin{enumerate}
    \item Let $\boldsymbol{F} = (F, \boldsymbol{u}, \boldsymbol{v})$ be an $( l,k)$-bilabelled graph. Its \emph{transpose} is the $(k, l)$-bilabelled graph $\boldsymbol{F}^*=(F,\boldsymbol{v},\boldsymbol{u})$.
    \item Let $\boldsymbol{F} = (F, \boldsymbol{u}, \boldsymbol{v})$ and $\boldsymbol{F}' = (F', \boldsymbol{u}', \boldsymbol{v}')$ be $( l,k)$-bilabelled and $( l',k')$-bilabelled, respectively. The \emph{tensor product} of $\boldsymbol{F}$ and $\boldsymbol{F}'$ is the $( l+ l',k+k')$-bilabelled graph $\boldsymbol{F}\otimes\boldsymbol{F}'=(F\sqcup F',\boldsymbol{u}\boldsymbol{u}',\boldsymbol{v}\boldsymbol{v}')$.
    \item Let $\boldsymbol{F}=(F,\boldsymbol{u},\boldsymbol{v})$ be an $( l,k)$-bilabelled graph and $\boldsymbol{F}'=(F',\boldsymbol{u}',\boldsymbol{v}')$ be a $(k,r)$-bilabelled graph. Their \emph{series composition} $\boldsymbol{F}\circ\boldsymbol{F}'$, also written $\boldsymbol{F}\cdot\boldsymbol{F}'$, is the $( l,r)$-bilabelled graph obtained from the disjoint union of $F$ and $F'$ by identifying the input vertex $v_i$ of $\boldsymbol{F}$ with the output vertex $u_i'$ of $\boldsymbol{F}'$ for every $i\in[k]$. We merge parallel edges into a single edge and retain loops. The output and input labels of the composite are the images of $\boldsymbol{u}$ and $\boldsymbol{v}'$, respectively.
\end{enumerate}

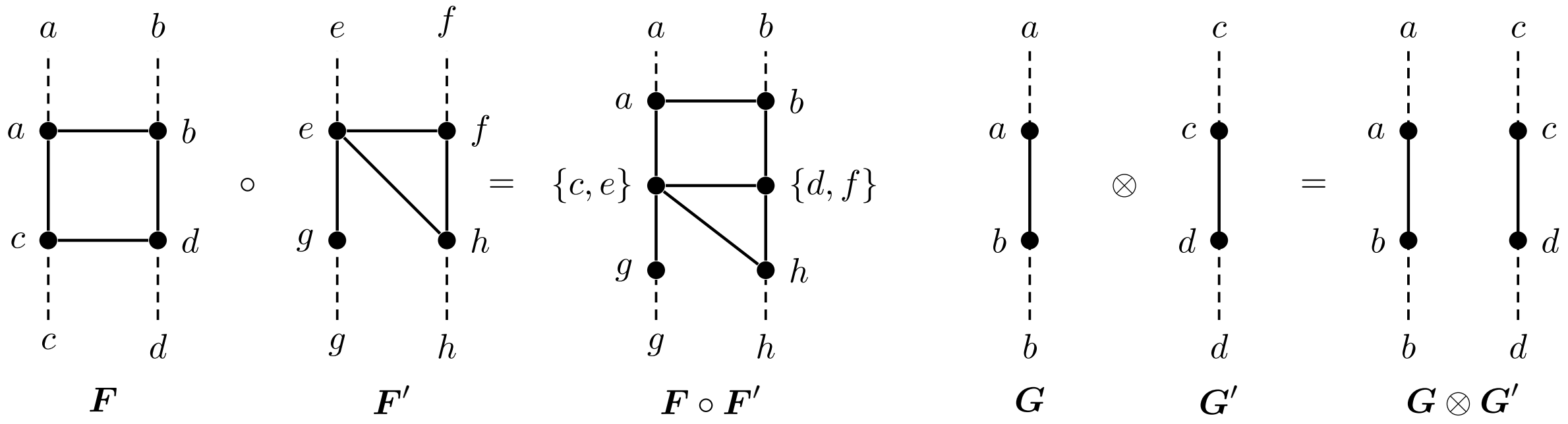
\begin{figure}[htbp]
    \centering
    \begin{tikzpicture}[bilabelled diagram]
        \foreach \x/\side/\outlabel/\inlabel in {
            0/left/a/c,1.1/right/b/d,2.9/left/e/g,4/right/f/h} {
            \node[vertex,label=\side:{$\outlabel$}] (\outlabel) at (\x,.55) {};
            \node[vertex,label=\side:{$\inlabel$}]  (\inlabel) at (\x,-.55) {};
            \draw[label wire] (\x,-1.35) node[below] {$\inlabel$} -- (\inlabel)
                              (\outlabel) -- (\x,1.35) node[above] {$\outlabel$};
        }
        \draw[graph edge] (a)--(c)--(d)--(b)--(a)
                          (e)--(f)--(h)--(e)--(g);
        \node at (2,0) {$\circ$};
        \node at (4.55,0) {$=$};
        \begin{scope}[xshift=6.1cm]
            \node[vertex,label=left:$a$]        (A) at (0,.85) {};
            \node[vertex,label=right:$b$]       (B) at (1.1,.85) {};
            \node[vertex,label=left:{$\{c,e\}$}]  (C) at (0,0) {};
            \node[vertex,label=right:{$\{d,f\}$}] (D) at (1.1,0) {};
            \node[vertex,label=left:$g$]        (G) at (0,-.85) {};
            \node[vertex,label=right:$h$]       (H) at (1.1,-.85) {};
            \draw[graph edge] (A)--(C)--(D)--(B)--(A)
                              (G)--(C)--(H)--(D);
            \draw[label wire] (0,-1.35) node[below] {$g$} -- (G)
                              (1.1,-1.35) node[below] {$h$} -- (H)
                              (A) -- (0,1.35) node[above] {$a$}
                              (B) -- (1.1,1.35) node[above] {$b$};
        \end{scope}
        \node at (.55,-2.15) {$\boldsymbol{F}$};
        \node at (3.45,-2.15) {$\boldsymbol{F}'$};
        \node at (6.65,-2.15) {$\boldsymbol{F}\circ\boldsymbol{F}'$};

        \begin{scope}[xshift=9.85cm]
            \foreach \x/\side/\outlabel/\inlabel in {
                0/left/a/b,1.9/left/c/d,3.8/left/a/b,4.9/right/c/d} {
                \draw[label wire] (\x,-1.35) node[below] {$\inlabel$} -- (\x,-.55)
                                  (\x,.55) -- (\x,1.35) node[above] {$\outlabel$};
                \draw[graph edge] (\x,-.55)--(\x,.55);
                \node[vertex,label=\side:{$\inlabel$}] at (\x,-.55) {};
                \node[vertex,label=\side:{$\outlabel$}] at (\x,.55) {};
            }
            \node at (.95,0) {$\otimes$};
            \node at (2.85,0) {$=$};
            \node at (0,-2.15) {$\boldsymbol{G}$};
            \node at (1.9,-2.15) {$\boldsymbol{G}'$};
            \node at (4.35,-2.15) {$\boldsymbol{G}\otimes\boldsymbol{G}'$};
        \end{scope}
    \end{tikzpicture}
    \caption{In $\boldsymbol{F}\circ\boldsymbol{F}'$ (left), $c$ is identified with $e$ and $d$ with $f$.
    In $\boldsymbol{G}\otimes\boldsymbol{G}'$ (right), the two edges remain disjoint.}
    \label{fig:series-and-tensor}
\end{figure}

In a diagram, transposition reflects the graph across a horizontal line.
For $\boldsymbol{F}\otimes\boldsymbol{F}'$, place $\boldsymbol{F}$ to the left of $\boldsymbol{F}'$.
For $\boldsymbol{F}\circ\boldsymbol{F}'$, place $\boldsymbol{F}$ above $\boldsymbol{F}'$ and join the matching boundary positions, as illustrated in Figure~\ref{fig:series-and-tensor}.

These combinatorial operations on bilabelled graphs correspond to algebraic operations on their homomorphism tensors. We formalize this in the following theorem:

\begin{theorem}[{\cite[full version, Lemmas~3.21, 3.23, and 3.24]{MancinskaRoberson}}]
    Let $\boldsymbol{F}$ be an $( l,k)$-bilabelled graph, $\boldsymbol{F}'$ an $( l',k')$-bilabelled graph, and $X$ a graph. Then the following hold.
    \begin{enumerate}
        \item $(\boldsymbol{F}^*)_X=(\boldsymbol{F}_X)^*$. Since $\boldsymbol{F}_X$ is a real matrix, the adjoint is the transpose.
        \item $(\boldsymbol{F\otimes F'})_X = \boldsymbol{F}_X \otimes \boldsymbol{F'}_X$. 
        \item If $k= l'$, then $(\boldsymbol{F}\circ\boldsymbol{F}')_X=\boldsymbol{F}_X\boldsymbol{F}'_X$.
    \end{enumerate}
\end{theorem}

\subsection{Graph Categories and Graph-Theoretic Quantum Groups}\label{sec:graph-categories}

\begin{figure}[htbp]
    \centering
    \begin{tikzpicture}[bilabelled diagram]
        \begin{scope}
            \draw[label wire] (0,0) node[below] {$a$} -- (0,1.6) node[above] {$a$};
            \node[vertex,label=right:$a$] at (0,.8) {};
            \node at (0,-.8) {$\boldsymbol{I}$};
        \end{scope}
        \begin{scope}[xshift=1.6cm]
            \draw[label wire] (0,.8) -- (0,1.6) node[above] {$a$};
            \node[vertex,label=right:$a$] at (0,.8) {};
            \node at (0,-.8) {$\boldsymbol{\eta}$};
        \end{scope}
        \begin{scope}[xshift=3.45cm]
            \draw[label wire] (-.45,0) node[below] {$a$} -- (0,.8) -- (0,1.6) node[above] {$a$}
                              (.45,0) node[below] {$a$} -- (0,.8);
            \node[vertex,label=right:$a$] at (0,.8) {};
            \node at (0,-.8) {$\boldsymbol{m}$};
        \end{scope}
        \begin{scope}[xshift=5.6cm]
            \draw[label wire] (-.45,1.6) node[above] {$a$} -- (0,.8) -- (.45,1.6) node[above] {$a$};
            \node[vertex,label=below:$a$] at (0,.8) {};
            \node at (0,-.8) {$\boldsymbol{c}$};
        \end{scope}
        \begin{scope}[xshift=7.75cm]
            \draw[label wire] (-.45,0) node[below] {$a$} -- (0,.8) -- (.45,0) node[below] {$a$};
            \node[vertex,label=above:$a$] at (0,.8) {};
            \node at (0,-.8) {$\boldsymbol{c}^*$};
        \end{scope}
        \begin{scope}[xshift=9.6cm]
            \draw[label wire] (0,0) node[below] {$b$} -- (0,.45)
                              (0,1.15) -- (0,1.6) node[above] {$a$};
            \draw[graph edge] (0,.45)--(0,1.15);
            \node[vertex,label=right:$b$] at (0,.45) {};
            \node[vertex,label=right:$a$] at (0,1.15) {};
            \node at (0,-.8) {$\boldsymbol{A}$};
        \end{scope}
        \foreach \x/\name/\hasedge in {11.85/S/0,14.4/E/1} {
            \begin{scope}[xshift=\x cm]
                \draw[label wire] (-.45,0) node[below] {$b$} -- (-.45,.55) -- (.45,1.6) node[above] {$b$}
                                  (.45,0) node[below] {$a$} -- (.45,.55) -- (-.45,1.6) node[above] {$a$};
                \ifnum\hasedge=1
                    \draw[graph edge] (-.45,.55)--(.45,.55);
                \fi
                \node[vertex,label=left:$b$] at (-.45,.55) {};
                \node[vertex,label=right:$a$] at (.45,.55) {};
                \node at (0,-.8) {$\boldsymbol{\name}$};
            \end{scope}
        }
    \end{tikzpicture}
    \caption{Basic bilabelled graphs. The solid edge distinguishes the edge-swap $\boldsymbol{E}$ from the swap $\boldsymbol{S}$.}
    \label{fig:special-bilabelled-graphs}
    \label{fig:edge-swap}
\end{figure}
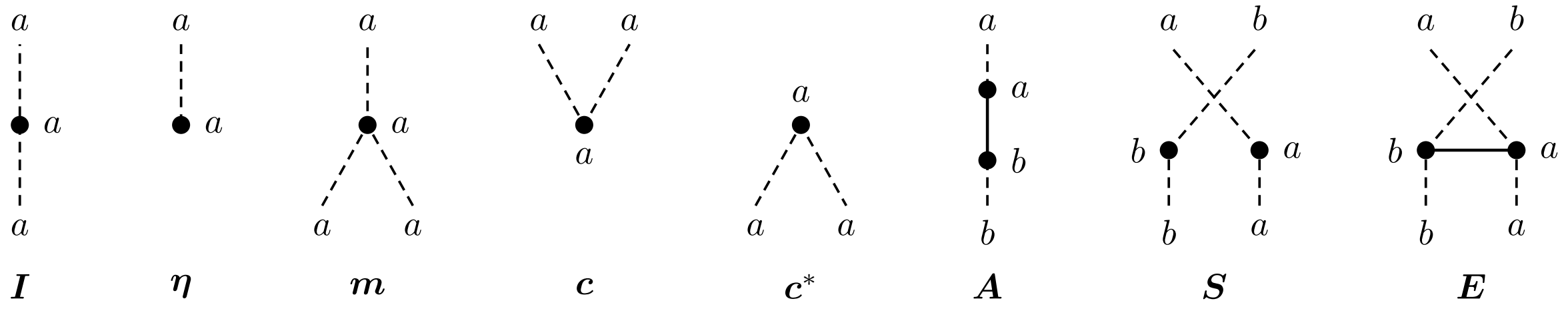

Let $a$ be the vertex of $K_1$. Following Man\v{c}inska and Roberson~\cite[full version, Examples~3.8 and 3.9]{MancinskaRoberson}, we use the identity $\boldsymbol{I}$, the unit $\boldsymbol{\eta}$, the multiplication graph $\boldsymbol{m}$, and the cup $\boldsymbol{c}$ given by
\[
\begin{aligned}
    \boldsymbol{I}&=(K_1,(a),(a)),&
    \boldsymbol{\eta}&=(K_1,(a),()),\\
    \boldsymbol{m}&=(K_1,(a),(a,a)),&
    \boldsymbol{c}&=(K_1,(a,a),()).
\end{aligned}
\]
The cup and its transpose, the \emph{cap} $\boldsymbol{c}^*$, satisfy
\[
    \boldsymbol{c}=\boldsymbol{m}^*\circ\boldsymbol{\eta},
    \qquad
    \boldsymbol{c}^*=\boldsymbol{\eta}^*\circ\boldsymbol{m}.
\]
On two vertices $a,b$, we use the \emph{swap} $\boldsymbol{S}$ and the \emph{edge-swap} $\boldsymbol{E}$ given by
\[
    \boldsymbol{S}=(2K_1,(a,b),(b,a)),
    \qquad
    \boldsymbol{E}=(K_2,(a,b),(b,a)).
\]
Both reverse the order of the two labels. Only $\boldsymbol{E}$ has an edge between the vertices.
Figure~\ref{fig:special-bilabelled-graphs} shows these graphs together with the adjacency graph $\boldsymbol{A}$ from Section~\ref{sec:bilabelled-graphs}.

\Needspace{7\baselineskip}
\begin{definition}[{\cite[full version, Definition~8.1]{MancinskaRoberson}, \cite[Definition~34]{seppelt2026quantum}}]
    Let $\calC\subseteq\calG$ be a family of bilabelled graphs, considered up to isomorphisms preserving both label tuples, and write $\calC( l,k)=\calC\cap\calG( l,k)$. We call $\calC$ a \emph{graph category} if it satisfies the following conditions.
    \begin{enumerate}
        \item $\boldsymbol{I}\in\calC(1,1)$ and $\boldsymbol{c}\in\calC(2,0)$.
        \item If $\boldsymbol{F}\in\calC( l,k)$ and $\boldsymbol{F}'\in\calC( l',k')$, then $\boldsymbol{F}\otimes\boldsymbol{F}'\in\calC( l+ l',k+k')$.
        \item If $\boldsymbol{F}\in\calC( l,k)$ and $\boldsymbol{F}'\in\calC(k,r)$, then $\boldsymbol{F}\circ\boldsymbol{F}'\in\calC( l,r)$.
        \item If $\boldsymbol{F}\in\calC( l,k)$, then $\boldsymbol{F}^*\in\calC(k, l)$.
    \end{enumerate}
\end{definition}

Let $\calC$ be a graph category, let $X$ be a graph, and put $H_X=\bbC^{V(X)}$ with its vertex basis $(e_x)_{x\in V(X)}$. Define
\[
    \bbC_X^{\calC}( l,k)
    =\operatorname{span}_{\bbC}\{\boldsymbol{F}_X:\boldsymbol{F}\in\calC( l,k)\}
    \subseteq B(H_X^{\otimes k},H_X^{\otimes l}).
\]
The matrix identities of the preceding subsection give closure under tensor product, composition, and adjoint. Moreover, $\boldsymbol{I}_X$ is the identity on $H_X$, and $\boldsymbol{c}_X$ sends $1$ to $\sum_{x\in V(X)}e_x\otimes e_x$. Thus $\bbC_X^{\calC}$, with morphism spaces $\bbC_X^{\calC}( l,k)$, is a concrete tensor category with duals~\cite[full version, Theorem~8.2]{MancinskaRoberson}.

By \cref{thm:woronowicz-tannaka-krein}, these spaces determine the \emph{graph-theoretic quantum group} $\bbO^{\calC}(X)$ associated with $\calC$ and $X$. Its fundamental representation $u=[u_{xy}]_{x,y\in V(X)}$ satisfies
\[
    \Mor(u^{\otimes k},u^{\otimes  l})=\bbC_X^{\calC}( l,k)
    \qquad( l,k\geq 0).
\]
In particular, each $\boldsymbol{F}\in\calC( l,k)$ gives an $( l,k)$-intertwiner $\boldsymbol{F}_X$ from $u^{\otimes k}$ to $u^{\otimes  l}$. Every graph-theoretic quantum group is an orthogonal compact matrix quantum group, with $\bbO^{\calC}(X)\subseteq\bbO_{\abs{V(X)}}^+$. For the empty graph we take $\bbO^{\calC}(X)$ to be the trivial group with fundamental representation $(1)$.

\begin{proposition}[Universal presentation]\label{prop:graph-theoretic-universal-presentation}
    Let $\calC$ be a graph category and $X$ a graph. Then $C(\bbO^{\calC}(X))$ is the universal unital $C^*$-algebra generated by the entries of $u=[u_{xy}]_{x,y\in V(X)}$ subject to $u_{xy}=u_{xy}^*$, $uu^{\mathsf T}=u^{\mathsf T}u=I$, and the intertwiner relations
    \begin{equation}\label{eq:graph-theoretic-intertwiner-relations}
        (\boldsymbol{F}_X\otimes 1)u^{\otimes k}
        =u^{\otimes l}(\boldsymbol{F}_X\otimes 1)
        \qquad(\boldsymbol{F}\in\calC( l,k),\  l,k\geq 0).
    \end{equation}
\end{proposition}
\begin{proof}
    Apply \cref{thm:woronowicz-tannaka-krein} to $\bbC_X^{\calC}$, as in Seppelt and Spitzer~\cite[Theorem~11 and the discussion following Definition~34]{seppelt2026quantum}. The intertwiner relations are linear in the intertwiner, so imposing them on the spanning tensors $\boldsymbol{F}_X$ is equivalent to imposing them on every element of $\bbC_X^{\calC}( l,k)$.
\end{proof}

\subsubsection*{Planar Bilabelled Graphs}

A bilabelled graph is \emph{planar} if it admits a drawing in a rectangle, with the boundary order of Section~\ref{sec:bilabelled-graphs}, in which no graph edges or label wires cross~\cite[full version, Definitions~5.3 and 5.4]{MancinskaRoberson}.
The family $\calP$ of planar bilabelled graphs is a graph category~\cite[full version, Remark~5.10 and Lemmas~5.12--5.14]{MancinskaRoberson}.

\begin{theorem}[{\cite[full version, Theorems~6.7 and 6.8]{MancinskaRoberson}}]\label{thm:MR-planar-intertwiners}
    The graph category of planar bilabelled graphs is generated by $\boldsymbol{\eta}$, $\boldsymbol{A}$, and $\boldsymbol{m}$ under composition, tensor product, and transpose:
    \[
        \calP=\langle\boldsymbol{\eta},\boldsymbol{A},\boldsymbol{m}\rangle_{\circ,\otimes,*}.
    \]
    Here the empty tensor product denotes the empty $(0,0)$-bilabelled graph.
    If $u$ is the fundamental representation of $\Qut(X)$ for a graph $X$, then for each $ l,k\geq 0$,
    \[
        \Mor(u^{\otimes k},u^{\otimes  l})
        =\operatorname{span}_{\bbC}\{\boldsymbol{F}_X:\boldsymbol{F}\in\calP( l,k)\}
        =\bbC_X^{\calP}( l,k).
    \]
\end{theorem}

It follows that $\bbO^{\calP}(X)\cong\Qut(X)$ by an isomorphism identifying their fundamental representations. For $\boldsymbol{F}=(F,(),())\in\calP(0,0)$ the homomorphism tensor has the single entry $\abs{\hom(F,X)}$. The loopless underlying graphs of $\calP(0,0)$ are precisely the planar graphs, including the empty graph. Man\v{c}inska and Roberson's main result~\cite[full version, Theorem~7.16]{MancinskaRoberson}, stated in \cref{thm:MR-planar}, says that $X\cong_{qc}Y$ if and only if
\[
    \abs{\hom(F,X)}=\abs{\hom(F,Y)}
    \qquad\text{for every planar graph }F.
\]

\subsubsection*{Adjoining the Edge-Swap}

Let $\calS$ be the graph category generated by $\calP$ and the edge-swap $\boldsymbol{E}$.
By \cref{thm:MR-planar-intertwiners},
\begin{equation}\label{eq:string-generators}
    \calS
    =\langle\calP,\boldsymbol{E}\rangle
    =\langle\boldsymbol{\eta},\boldsymbol{A},\boldsymbol{m},\boldsymbol{E}\rangle_{\circ,\otimes,*}.
\end{equation}
We write $\calS_{\mathrm{cl}}$ for the class of underlying graphs of loopless members of $\calS(0,0)$.
In Section~\ref{sec:string-graphs} we identify this class with the string graphs.

\section{Oracularized Quantum Isomorphism}

This section formally introduces the oracularized quantum isomorphism game and proves a number of foundational results. In particular, we establish a strong connection between oracularized quantum isomorphism and Bichon's quantum automorphism groups of graphs, which will prove instrumental in establishing a homomorphism indistinguishability characterization of oracularized quantum isomorphism in the next section. We note that an oracularized isomorphism game for relational structures is introduced and studied in \cite{Karamlou}. Although our presentation differs slightly, this game is equivalent to ours if the relational structures in question are graphs.

\subsection{Definition and Preliminary Results}
\begin{definition}
\label{def:orcular-game}
Let $X$ and $Y$ be graphs with $\abs{V(X)} = \abs{V(Y)}$ and $\abs{E(X)}=\abs{E(Y)}$. We define a bisynchronous nonlocal game called the \emph{$X,Y$-oracularized graph isomorphism game} as follows: $I_A = I_B = V(X) \sqcup E(X)$, and $O_A = O_B = V(Y) \sqcup E(Y)$. In each round of the game, the verifier picks a pair of questions $(x,x')$ uniformly at random from $(V(X)\sqcup E(X))^2$ and sends them to Alice and Bob respectively. In order to win a round of the game, Alice and Bob are required to answer with $y,y'$ such that:
\begin{enumerate}
    \item $x = x'$ if and only $y = y'$, i.e., the game is bisynchronous;
    \item If $x,x' \in V(X)$, then Alice and Bob are required to answer with $y,y' \in V(Y)$ such that $\rel_X(x,x') = \rel_Y(y,y')$.
    \item If $x,x' \in E(X)$, then Alice and Bob are required to answer with $y,y' \in E(Y)$ such that $\rel_{L(X)}(x,x') = \rel_{L(Y)}(y,y')$.  
    \item If $x \in V(X)$ and $x' \in E(X)$, then Alice and Bob are required to answer with $y \in V(Y)$ and $y' \in E(Y)$ such that $ x\in x'$ if and only if $y \in y'$. 
    \item Similarly, if $x \in E(X)$ and $x' \in V(X)$, then Alice and Bob are required to answer with $y \in E(Y)$ and $y' \in V(Y)$ such that $x' \in x$ if and only $y' \in y$.  
\end{enumerate}
\end{definition}

One can verify the following: 
\begin{proposition}
    Let $X, Y$ be two graphs with $\abs{V(X)} = \abs{V(Y)}$ and $\abs{E(X)} = \abs{E(Y)}$. Then, there is a perfect classical strategy for the $X,Y$-oracularized graph isomorphism game if and only if $X \cong Y$.
\end{proposition}

Hence, for $t \in \{loc,q,qa,qc\}$ we shall write $X \cong_t^{or} Y$ if the $X, Y$-oracularized graph isomorphism game has a perfect $t$-strategy. For our convenience, we shall say that there is an \emph{oracularized $t$-quantum isomorphism} from $X$ to $Y$, or that $X$ and $Y$ are $t$-quantum isomorphic in the oracularized setting. In particular, $loc$-quantum isomorphism and $loc$-oracularized quantum isomorphism are both equivalent to graph isomorphism. 

We declare $X\cong_t^{or}Y$ to be false whenever the graphs have different numbers of vertices or different numbers of edges. This convention agrees with the counting characterization in \cref{thm:main-result-informal}, since $K_1$ and $K_2$ are string graphs whose homomorphism counts determine the numbers of vertices and edges, respectively.

We shall now show that the game $*$-algebra of the $X,Y$-oracularized graph isomorphism game is a quotient of that of the $X,Y$-graph isomorphism game by certain commutation relations similar to the ones that appear in the definition of Bichon's quantum automorphism groups of graphs. Let us denote the $X,Y$-oracularized graph isomorphism game by $G^{or}(X,Y)$ and the $X,Y$-graph isomorphism game by $G(X,Y)$.

Baziotis, Chatzinikolaou, and Hoefer obtain the same quotient presentation for their synchronous hypergraph isomorphism game on simple graphs~\cite[Proposition~3.10]{chatznikolau}.

\begin{theorem}\label{thm:orac-game-algebra}
    Let $X,Y$ be graphs with $\abs{V(X)} = \abs{V(Y)}$ and $\abs{E(X)} = \abs{E(Y)}$. Then, $\calA(G^{or}(X,Y)) \cong \calA(G(X,Y))/\calI$, where $$\calI = \braket{[p_{xy},p_{x'y'}] \mid xx' \in E(X) \text{ and } yy' \in E(Y)}.$$
\end{theorem}
\begin{proof}
    Let $\{p_{x,y}\}_{x \in V(X)\sqcup E(x), y \in V(Y) \sqcup E(Y)}$ denote the generators of $\calA(G^{or}(X,Y))$. It follows from the definition of the graph isomorphism game that we have $p_{xy} = 0$ whenever $x\in V(X)$ and $y \in E(Y)$ or $x \in E(X)$ and $y \in V(Y)$. Hence the matrix $e = [p_{x,y}]_{x\in V(X), y \in V(Y)}$ is a magic unitary. Furthermore, we have $p_{xy}p_{x'y'} = 0$, whenever $\rel_X(x,x') \neq \rel_Y(y,y')$.

    Next, we prove that $G^{or}(X,Y)$ is generated by $\{p_{xy}\}_{x\in V(X), y\in V(Y)}$. In order to do this, it suffices to show that for all $xx' \in E(X)$ and $yy' \in E(Y)$, $p_{xx',yy'}$ is a polynomial in $\{p_{x,y}\}_{x\in V(X), y\in V(Y)}$. Now, let us consider $p_{xx',yy'}$:

    \begin{align*}
        p_{xx',yy'} & = p_{xx', yy'} \left( \sum_{y''\in V(Y) \sqcup E(Y)} p_{x,y''} \right)\\
        & = p_{xx', yy'} \left( \sum_{y''\in V(Y)} p_{x,y''} \right) \\
        & = p_{xx', yy'}(p_{xy} + p_{xy'})
    \end{align*}
    Here, the last equality follows from the fact that whenever $x\in xx'$, $p_{xx',yy'} p_{xy''} = 0$, unless $y'' \in yy'$. Moreover, since $p_{xx', yy'}$, $p_{xy}, p_{xy'}$ are self-adjoint, one can write $p_{xx', yy'} = (p_{xy}+p_{xy'}) p_{xx',yy'}$. Similarly, one can prove that $p_{xx',yy'} = p_{xx',yy'}(p_{x'y}+p_{x'y'}) = (p_{x'y}+p_{x'y'})p_{xx',yy'}$. Hence, one has 
    \begin{align*}
        p_{xx',yy'} & = p_{xx',yy'}(p_{x'y} + p_{x'y'}) = p_{xx',yy'}(p_{xy}+p_{xy'})(p_{x'y} + p_{x'y'}) = p_{xx',yy'}(p_{xy}p_{x'y'} + p_{xy'}p_{x'y})
    \end{align*}

    Now, let us consider $p_{xy}p_{x'y'} + p_{xy'}p_{x'y} = (p_{xy}+p_{xy'})(p_{x'y} + p_{x'y'})$. We have: 
    \begin{align*}
        (p_{xy}+p_{xy'})(p_{x'y} + p_{x'y'}) & = (p_{xy}+p_{xy'})\left (\sum_{e \in E(X)} p_{e, yy'} \right) (p_{x'y} + p_{x'y'}) \\
        & = (p_{xy}+p_{xy'})p_{xx',yy'}(p_{x'y} + p_{x'y'})\\
        & = p_{xx',yy'}(p_{xy}+p_{xy'})(p_{x'y} + p_{x'y'})\\
        & = p_{xx',yy'}(p_{xy}p_{x'y'} + p_{xy'}p_{x'y}).
    \end{align*}
    Hence, we have $p_{xx',yy'} = p_{xy}p_{x'y'} + p_{xy'}p_{x'y}$, as required. 
    
    Now, we will verify the commutation relations. In other words, we will show that $p_{xy}p_{x'y'} = p_{x'y'}p_{xy}$, whenever $xx'\in E(X)$ and $yy' \in E(Y)$. Since $p_{xx', yy'} = p_{xy}p_{x'y'} + p_{xy'}p_{x'y}$ is self-adjoint, we have $p_{xy}p_{x'y'} + p_{xy'}p_{x'y} = p_{x'y'}p_{xy} + p_{x'y}p_{xy'}$. Multiplying by $p_{xy}$ from the left, we get: 
    \begin{align*}
        p_{xy}(p_{xy}p_{x'y'} + p_{xy'}p_{x'y}) = p_{xy}(p_{x'y'}p_{xy} + p_{x'y}p_{xy'}) \Rightarrow p_{xy}p_{x'y'} = p_{xy}p_{x'y'}p_{xy}. 
    \end{align*}
    Since, the RHS is self-adjoint, so is the LHS, which immediately gives us $p_{xy}p_{x'y'} = p_{x'y'}p_{xy}$. Hence, it follows from the universal property of $\calA(G(X,Y))/\calI$ that there is a surjective $*$-homomorphism from $\calA(G(X,Y))/\calI$ to $\calA(G^{or}(X,Y))$. 

    For the reverse map, write $u_{xy}=p_{xy}+\calI$ and $U=[u_{xy}]$. For $e=xx'\in E(X)$ and $f=yy'\in E(Y)$, let $q_{ef}=u_{xy}u_{x'y'}+u_{xy'}u_{x'y}$. Each summand is a product of commuting projections, and the two products are orthogonal by row orthogonality of $U$. Thus $q_{ef}$ is a projection. Fixing $e=xx'$ and counting each target edge twice gives
    \begin{align*}
        \sum_{f\in E(Y)}q_{ef}
        &=\sum_{f=yy'\in E(Y)}(u_{xy}u_{x'y'}+u_{xy'}u_{x'y})\\
        &=\frac12\sum_{y\in V(Y)}(u_{xy}+u_{x'y})
            \sum_{\substack{y'\in V(Y)\\ yy'\in E(Y)}}(u_{xy'}+u_{x'y'}).
    \end{align*}
    Put $a_y=u_{xy}+u_{x'y}$. Each $a_y$ is a projection by column orthogonality, and $\sum_y a_y=2\cdot 1$. For distinct nonadjacent $y,y'$, the same-row products vanish by orthogonality and the other products vanish by adjacency preservation, so $a_ya_{y'}=0$. Hence
    \[
        \sum_{f\in E(Y)}q_{ef}
        =\frac12\sum_{y\in V(Y)}a_y(2\cdot 1-a_y)
        =\frac12\sum_{y\in V(Y)}a_y=1.
    \]

	Fix $e=xx'$. The entries $u_{xy}$ and $u_{x'y'}$ commute for all $y,y'\in V(Y)$. If $yy'\in E(Y)$. This follows from Bichon's commutation relations when $yy' \in E(Y)$ and $u_{xy}u_{x'y'} = u_{x'y'}u_{xy}= 0$ when $yy'\notin V(Y)$. Now let $f=yy'$ and $f'=y''y'''$ be distinct edges of $Y$. Then
    \begin{align*}
        q_{ef}q_{ef'}
        &= (u_{xy}u_{x'y'}+u_{xy'}u_{x'y})
           (u_{xy''}u_{x'y'''}+u_{xy'''}u_{x'y''})\\
        &= u_{xy}u_{xy''}u_{x'y'}u_{x'y'''}
           + u_{xy}u_{xy'''}u_{x'y'}u_{x'y''} + u_{xy'}u_{xy''}u_{x'y}u_{x'y'''}
           + u_{xy'}u_{xy'''}u_{x'y}u_{x'y''}\\
        &=0.
    \end{align*}
   Applying this calculation and the row-sum calculation to $U^{\mathsf T}$ gives column orthogonality and shows that column sums of $[q_{ef}]$ are 1, thus establishing that it is a magic unitary.

    If $e, e'$ are distinct edges with a common vertex and $f, f'$ are disjoint, write $e=xx'$, $e'=x'x''$, $f=yy'$ and $f'=y''y'''$. Then
    \begin{align*}
        q_{ef}q_{e'f'}
        &=(u_{xy}u_{x'y'}+u_{xy'}u_{x'y})
          (u_{x'y''}u_{x''y'''}+u_{x'y'''}u_{x''y''})\\
          & = u_{xy}u_{x'y'}u_{x'y''}u_{x''y'''} + u_{xy}u_{x'y'}u_{x'y'''}u_{x''y''} + u_{xy'}u_{x'y}u_{x'y''}u_{x''y'''} + u_{xy'}u_{x'y}u_{x'y'''}u_{x''y''}\\ 
        &=0.
    \end{align*}

    By a similar argument, we can show that if $f, f'$ are distinct edges with a common vertex and $e, e'$ are disjoint edges, then $q_{ef}q_{e'f'} = 0$. For a vertex question $x$ and an edge question $e$, suppose first that $x\in e=xx'$ and $y\notin f=y'y''$. Then
    \[
        u_{xy}q_{ef}=(u_{xy}u_{xy'})u_{x'y''}+(u_{xy}u_{xy''})u_{x'y'}=0.
    \]
    If $x\notin e=x'x''$ and $y\in f=yy'$, then
    \[
        u_{xy}q_{ef}=(u_{xy}u_{x'y})u_{x''y'}+(u_{xy}u_{x''y})u_{x'y'}=0.
    \]
     Interchanging $X$ and $Y$ and using $U^{\mathsf T}$ gives us the rest of the relations to show that $\{u_{xy}\}_{x\in V(X), y \in V(Y)}$ and $\{q_{ef}\}_{e\in E(X), f \in E(Y)}$ satisfy the defining relations of $\calA(G^{or}(X,Y))$. 

     Hence, it follows from the universal property of $\calA(G^{or}(X,Y))$ that $p_{xy} \mapsto p_{xy} + \calI$, for $x\in V(X)$ and $y \in V(Y)$, and $p_{ef} \mapsto (p_{xy}p_{x'y'} + p_{xy'}p_{x'y}) + \calI$, for $e=xx' \in E(X)$ and $f=yy' \in E(Y)$, defines a surjective $\ast$-homomorphism from $\calA(G^{or}(X,Y))$ to $\calA(G(X,Y))/\calI$. Moreover, it is easy to see that these $\ast$-homomorphisms are inverses of each other. Hence, we have $\calA(G^{or}(X,Y))\cong \calA(G(X,Y))/\calI$ as required.
\end{proof}

As an immediate consequence of the above, we have the following:

\begin{corollary}\label{cor:oracularized-magic-unitary}
    Let $X, Y$ be two graphs with $\abs{V(X)} = \abs{V(Y)}$ and $\abs{E(X)} = \abs{E(Y)}$. Then, the following are equivalent: 
    \begin{enumerate}
        \item $X \cong_{qc}^{or} Y$;
        \item there is a magic unitary $u = [u_{xy}]_{x\in V(X), y \in V(Y)}$ in a $C^*$-algebra $\calA$ equipped with a tracial state $\tau$, such that:
        \begin{enumerate}[label = \roman*.]
            \item $A_X u = u A_Y$ and
            \item $[u_{xy}, u_{x'y'}] = 0$, whenever $xx' \in E(X)$ and $yy' \in E(Y)$. 
        \end{enumerate}
    \end{enumerate}
\end{corollary}

\begin{corollary}\label{cor:oracularized-implies-non-oracularized}
    Let $X,Y$ be two graphs with $\abs{V(X)} = \abs{V(Y)}$ and $\abs{E(X)} = \abs{E(Y)}$. Then, for $t \in \{loc, q, qa, qc\}$, $X \cong_{t}^{or} Y$ implies $X \cong_{t} Y$
\end{corollary}

One can study the $X,X$-oracularized graph isomorphism game, or the $X$-oracularized graph automorphism game. Then, this game is a bisynchronous \emph{transitive nonlocal game}~\cite{kar2024transitive}. It follows from~\cite[Theorem IV.2]{kar2024transitive} that its game $C^*$-algebra is the $C^*$-algebra of a compact quantum group. We also have the following algebraic identification.

\begin{corollary}\label{cor:oracularized-automorphism-hopf-algebra}
   Let $X$ be a graph. Then $\calA(G^{or}(X,X)) \cong \pol[\Qut_{\Bic}(X)]$.
\end{corollary}

It should be noted that if either $X$ or $Y$ has no $4$-cycles, then oracularized quantum isomorphism is equivalent to quantum isomorphism. This follows from a slight modification of an argument for quantum automorphism groups given by Schmidt~\cite[Theorem~3.4]{Schmidt}:

\begin{proposition}\label{prop:no-4-cycle}
    Let $X, Y$ be graphs with $\abs{V(X)} = \abs{V(Y)}$ and $\abs{E(X)} = \abs{E(Y)}$. If $Y$ contains no four-cycle, then
    $\calA(G(X,Y)) \cong \calA(G^{or}(X,Y))$.
\end{proposition}
\begin{proof}
    Let $\{p_{xy}\}_{x\in V(X),\,y\in V(Y)}$ denote the generators of
    $\calA(G(X,Y))$. By~\cref{thm:orac-game-algebra}, it suffices to show that
    $p_{xy}p_{x'y'} = p_{x'y'}p_{xy}$ whenever
    $xx'\in E(X)$ and $yy'\in E(Y)$. We have
    \begin{align*}
        p_{xy}p_{x'y'}
        &= p_{xy}p_{x'y'}\sum_{y''\in V(Y)}p_{xy''}\\
        &= p_{xy}p_{x'y'}
        \sum_{\substack{y''\in V(Y):\\ y'y''\in E(Y)}}p_{xy''}.
    \end{align*}

    Suppose that $y''\ne y$ and $y'y''\in E(Y)$. Then
    \begin{align*}
        0=p_{xy}p_{xy''}
        &= p_{xy}\left(\sum_{y'''\in V(Y)}p_{x'y'''}\right)p_{xy''}\\
        &= p_{xy}\left(
        \sum_{\substack{y'''\in V(Y):\\
        yy''',\,y''y'''\in E(Y)}}p_{x'y'''}
        \right)p_{xy''}= p_{xy}p_{x'y'}p_{xy''}.
    \end{align*}
    The last equality follows because $y'$ is the unique common neighbour
    of $y$ and $y''$: any other common neighbour $y'''$ would give a
    four-cycle $y,y',y'',y'''$ in $Y$. Hence,
    \[
        p_{xy}p_{x'y'}
        = p_{xy}p_{x'y'}
        \sum_{\substack{y''\in V(Y):\\ y'y''\in E(Y)}}p_{xy''}
        = p_{xy}p_{x'y'}p_{xy}.
    \]
    Since the right-hand side is self-adjoint, so is the left-hand side.
    Thus $p_{xy}p_{x'y'}=p_{x'y'}p_{xy}$, as required.
\end{proof}

As an immediate consequence, we have the following:

\begin{corollary}
    Let $X, Y$ be graphs with $\abs{V(X)} = \abs{V(Y)}$ and $\abs{E(X)} = \abs{E(Y)}$ at least one of which has no $4$-cycles. Then, for $t \in \{q,qa,qc\}$ $X \cong_{t}^{or} Y$ if and only if $X \cong_t Y$.
\end{corollary}

\subsection{Connections with Bichon's Quantum Automorphism Groups of Graphs}
In this subsection, we establish a strong connection between oracularized quantum isomorphism and Bichon's quantum automorphism groups of graphs, which mirrors the connection between quantum isomorphism of graphs and Banica's quantum automorphism groups of graphs. First, we prove some intermediate results that we need: 

\begin{lemma}\label{lem:magic-unitary-distance}
    Let $X$ be a graph and let $p = [p_{xy}]_{x,y \in V(X)}$ be the fundamental representation of $\Qut_{\Bic}(X)$. Then, $p_{xy}p_{x'y'} = 0$ whenever $d(x,x') \neq d(y,y')$. In particular, if $x,x'$ are in the same connected component and $y,y'$ are not, or if $y,y'$ are in the same connected component and $x,x'$ are not, then $p_{xy}p_{x'y'} = 0$.
\end{lemma}
\begin{proof}
    First, note that if $d(x,x') = 0$ and $d(y,y') \neq 0$, then $x=x'$ and $y\neq y'$, so that $p_{xy}p_{x'y'} = p_{xy}p_{xy'} = 0$, by row orthogonality. Similarly, if $d(x,x')\neq 0$ and $d(y,y') = 0$, then $p_{xy}p_{x'y'} = p_{xy}p_{x'y} = 0$. Let us assume $0 < n = d(x,x') < d(y,y')$. Hence, there is a path $x=x_0, x_1,...,x_n = x'$ from $x$ to $x'$. Hence, we have:
    \begin{align*}
        p_{xy}p_{x'y'} = p_{xy}(\sum_{y_1 \in V(X)} p_{x_1y_1})\dots (\sum_{y_{n-1} \in V(X)}p_{x_{n-1}y_{n-1}}) p_{x'y'} 
        & = 0,
    \end{align*}
    where the last step follows since there is no path of length $n$ between $y, y'$ so that in any summand of the type $p_{xy}p_{x_1y_1}\dots p_{x_{n-1}y_{n-1}}p_{x'y'}$ there is some $i \in \{0,1,\dots, n-1\}$ such that $y_{i}y_{i+1} \notin E(X)$, which implies that $p_{x_iy_i}p_{x_{i+1}y_{i+1}} = 0$. Similarly, we can show that if $d(x,x')>d(y,y')$ then $p_{xy}p_{x'y'} = 0$. 
\end{proof}

It should be noted that the above lemma does not use Bichon's commutation relations and also holds true for the generators of $\Qut(X)$. It was proved in this context by Schmidt~\cite[Lemma 3.2]{schmidt2020quantum}, but we have included the above proof for completeness. 

\begin{lemma}\label{lem:disjoint-union-magic-unitary}
    Let $X, Y$ be connected graphs with $\abs{V(X)} = \abs{V(Y)}$ and $\abs{E(X)} = \abs{E(Y)}$. Let $[p_{x,y}]_{x,y \in V(X)\sqcup V(Y)}$ be the fundamental representation of $\Qut_{\Bic}(X\sqcup Y)$. Then, one has the following: 
    \begin{enumerate}[label = \roman*.]
        \item For any $x \in V(X)$ and $y \in V(Y)$, 
        $$\sum_{y' \in V(Y)} p_{xy'} = \sum_{x'\in V(X)} p_{x'y}.$$
        In other words, the rows and columns of the submatrix with rows indexed by $V(X)$ and columns indexed by $V(Y)$ sum to the same projection, $p$. 
        \item If $p\neq 0$, the matrix $P_{XY} = [p_{x,y}]_{x\in V(X), y \in V(Y)}$ is a magic unitary in the $C^*$-algebra $pC(\Qut_{\Bic}(X \sqcup Y))p$ such that $A_XP_{XY} = P_{XY}A_Y$, and $[p_{xy}, p_{x'y'}] = 0$ whenever $xx'\in E(X)$ and $yy' \in E(Y)$. 
    \end{enumerate}
\end{lemma}
\begin{proof}
Fix an $x \in V(X)$ and $ y \in V(Y)$ and consider $\sum_{y' \in V(Y)} p_{xy'}$, 
\begin{align*}
    \sum_{y' \in V(Y)} p_{xy'} & = (\sum_{y' \in V(Y)} p_{xy'})(\sum_{x'\in V(X)\sqcup V(Y)} p_{x'y})\\
    & = (\sum_{y' \in V(Y)} p_{xy'})(\sum_{x'\in V(X)} p_{x'y})\\
    & = (\sum_{y' \in V(X) \sqcup V(Y)} p_{xy'})(\sum_{x'\in V(X)} p_{x'y})\\
    & = \sum_{x'\in V(X)} p_{x'y},
\end{align*}
    where the second and the third equalities follow from~\Cref{lem:magic-unitary-distance}.
    
    Hence, the rows and columns of the submatrix with rows indexed by $V(X)$ and columns indexed by $V(Y)$ sum to the same projection, $P$, so that the matrix $P_{XY}$ is indeed a magic unitary when one restricts to the corner $C^*$-algebra $pC(\Qut_{\Bic}(X \sqcup Y))p$. It is also easy to see that $\rel_{X}(x,x') \neq \rel_Y(y,y')$ if and only if $\rel_{X\sqcup Y}(x,x') \neq \rel_{X \sqcup Y}(y,y')$. Hence, $P_{XY}$ is indeed a magic unitary that intertwines the adjacency matrices $A_X$ and $A_Y$. 
\end{proof}

The following is the analogue of \cref{thm:ordinary-qiso-orbit-criterion} for oracularized quantum isomorphism and Bichon's quantum automorphism groups.

\begin{theorem}\label{thm:orac-qiso-bic-qaut-correspondence}
    Let $X$ and $Y$ be connected graphs with $\abs{V(X)} = \abs{V(Y)}$ and $\abs{E(X)} = \abs{E(Y)}$. Then, the following are equivalent: 
    \begin{enumerate}[label = \roman*.]
        \item $X \cong_{qc}^{or} Y$, i.e., $X$ and $Y$ are $qc$-quantum isomorphic in the oracularized setting; 
        \item there is an $x \in V(X)$ and $y \in V(Y)$ such that $p'_{xy} \neq 0$, where $p'$ is the fundamental representation of $\Qut_{\Bic}(X \sqcup Y)$. In other words, there is an orbit of $\Qut_{\Bic}(X\sqcup Y)$ that intersects both $V(X)$ and $V(Y)$. 
    \end{enumerate}
\end{theorem}
\begin{proof}
    Write $p_{xy}=p'_{xy}$ for the entries of the $X$-to-$Y$ block. First, we prove \textit{ii.} $\implies$ \textit{i.} If \textit{ii.} holds, then it follows from~\Cref{lem:disjoint-union-magic-unitary} that the rows and columns of the matrix $[p_{xy}]_{x\in V(X), y \in V(Y)}$ sum to the same projection $p$. Hence, $[p_{xy}]_{x\in V(X), y \in V(Y)}$ is a magic unitary in the $C^*$-algebra $pC(\Qut_{\Bic}(X\sqcup Y))p$ such that:
    \begin{itemize}
        \item $p_{xy}p_{x'y'} = 0$ whenever $\rel_X(x,x') \neq \rel_Y(y,y')$ and
        \item $[p_{xy},p_{x'y'}] = 0$ whenever $xx'\in E(X)$ and $yy'\in E(Y)$.
    \end{itemize}
    Hence, by the universal property of $\calA(G^{or}(X,Y))$, there is a unital $\ast$-homomorphism from $\calA(G^{or}(X,Y))$ to $pC(\Qut_{\Bic}(X\sqcup Y))p$.

    Let $h$ denote the Haar state on $\Qut_{\Bic}(X\sqcup Y)$, which is tracial. It follows from~\cite[Theorem 4.2]{lupini2020nonlocal} that $h(p)\neq 0$. Indeed, if $p_{xy} \neq 0$, then $h(p) \geq h(p_{xy}) = h(p_{xy}p_{xy}) = \frac{1}{\Omega_i} > 0$, where $\Omega_i$ is the size of the orbit that $x$ (and $y$) lies in. Hence, $\tau(a) \coloneq \frac{h(a)}{h(p)}$ defines a tracial state on $pC(\Qut_{\Bic}(X\sqcup Y))p$. Now, it follows from~\cref{thm:game-algebra-strategies} that $X\cong_{qc}^{or} Y$.
    
    For the converse, let us assume that $X \cong_{qc}^{or} Y$. In particular, we may assume that there is a $C^*$-algebra $\calA$ with projections $e=[e_{xy}]_{x\in V(X), y \in V(Y)}$ forming a magic unitary such that $A_Xe=eA_Y$ and $[e_{xy}, e_{x'y'}] = 0$ whenever $xx'\in E(X)$ and $yy' \in E(Y)$. Then, it is easy to see that $p'_{xy} \mapsto e_{xy}$, $p'_{y'x'} \mapsto e_{x'y'}$, $p'_{xx'}\mapsto 0$, $p'_{yy'}\mapsto 0$, for all $x,x'\in V(X)$ and $y,y' \in V(Y)$, defines a $\ast$-homomorphism $\pi$ from $C(\Qut_{\Bic}(X\sqcup Y))$ to $\calA$. In particular, there is some $x \in V(X)$ and $y \in V(Y)$ such that $\pi(p'_{xy}) = e_{xy} \neq 0$, so that $p'_{xy} \neq 0$, as required.
\end{proof}

The following characterizes perfect strategies for the $X,Y$-oracularized graph isomorphism game for connected graphs:

\begin{theorem}\label{thm:existence-of-oracularized-strategies}
    Let $X, Y$ be connected graphs with $\abs{V(X)} = \abs{V(Y)}$ and $\abs{E(X)} = \abs{E(Y)}$. Then, the $X,Y$-oracularized graph isomorphism game has
    \begin{enumerate}
        \item a perfect classical or $loc$ strategy ($X \cong Y$) if and only if $\calA(G^{or}(X,Y))$ admits a character, i.e., a unital $\ast$-homomorphism to $\bbC$;
        \item a perfect finite-dimensional quantum strategy ($X \cong_{q}^{or} Y$) if and only if $\calA(G^{or}(X,Y))$ admits a finite-dimensional representation, i.e., a unital $\ast$-homomorphism into $M_d(\bbC)$ for some $d\in \mathbb{N}$;
        \item a perfect $qa$ strategy ($X \cong_{qa}^{or} Y$) if and only if $\calA(G^{or}(X,Y))$ admits a unital $\ast$-homomorphism into a tracial ultrapower of the hyperfinite II$_1$ factor $\mathcal{R}$ with respect to a non-principal ultrafilter on $\mathbb N$,
        \item a perfect $qc$ strategy ($X \cong_{qc}^{or} Y$) if and only if $\calA(G^{or}(X,Y))\ne 0$.
    \end{enumerate}
\end{theorem}
\begin{proof}
    Parts \textup{(1)}--\textup{(3)} follow from \cref{thm:game-algebra-strategies}. In order to see that \textup{(4)} is sufficient for an oracularized qc-isomorphism, suppose $\calA(G^{or}(X,Y))\neq 0$ and let $e=[e_{xy}]_{x\in V(X), y \in V(Y)}$ be the magic unitary of generators indexed by the vertices and let $[p_{xy}]_{x,y\in V(X \sqcup Y)}$ be the fundamental representation of $\Qut_{Bic}(X\sqcup Y)$. By the same argument as in the proof of~\cref{thm:orac-qiso-bic-qaut-correspondence}, the assignment below defines a $*$-homomorphism from $\pol[\Qut_{Bic}(X\sqcup Y)]$ to $\calA(G^{or}(X,Y))$. 
    \begin{align*}
        p_{xy} \mapsto \begin{cases}
            e_{xy} \text{ if } x\in V(X) \ \& \ y \in V(Y)\\
            e_{yx} \text{ if } y \in V(X) \ \& \ x \in V(Y)\\
            0 \text{ otherwise.}
        \end{cases}
    \end{align*}
    Since $[e_{xy}]_{x\in V(X), y\in V(Y)}$ forms a magic unitary and $\calA(G^{or}(X,Y)) \neq 0$, we have that $e_{xy} \neq 0$ for some $x\in V(X)$ and $y \in V(Y)$, so that $p_{xy} \neq 0$ for some $x\in V(X)$ and $y \in V(Y)$. Hence, it follows from~\cref{thm:orac-qiso-bic-qaut-correspondence} that $X\cong_{qc}^{or} Y$. 
\end{proof}

Next, we note that oracularized quantum isomorphisms can be composed. More formally, we have the following: 

\begin{proposition}
    Let $X, Y, Z$ be connected graphs with $\abs{V(X)} = \abs{V(Y)} = \abs{V(Z)}$ and $\abs{E(X)} = \abs{E(Y)} = \abs{E(Z)}$. Then, for $t \in \{loc, q, qa, qc\}$, $X \cong_{t}^{or} Y$ and $Y \cong_t^{or} Z$ implies $X \cong_t^{or} Z$.
\end{proposition}
\begin{proof}
    Let $[p_{xy}]_{x\in V(X), y \in V(Y)}$, $[p_{yz}]_{y\in V(Y), z \in V(Z)}$, and $[p_{xz}]_{x\in V(X), z \in V(Z)}$ be the magic unitaries generating $\calA(G^{or}(X,Y))$, $\calA(G^{or}(Y,Z))$, and $\calA(G^{or}(X,Z))$ respectively. Consider $q_{xz} = \sum_{y \in V(Y)} p_{xy} \otimes p_{yz}$. It is easy to verify that $[q_{xz}]_{x\in V(X), z\in V(Z)}$ is a magic unitary. 
    
    Now, consider $q_{xz} q_{x'z'}$ for some $x,x'\in V(X)$ and $z,z'\in V(Z)$ such that $\rel_X(x,x') \neq \rel_Z(z,z')$. We have $$q_{xz}q_{x'z'} = \sum_{y,y'\in V(Y)} p_{xy}p_{x'y'} \otimes p_{yz}p_{y'z'}.$$
    Since $\rel_X(x,x') \neq \rel_Z(z,z')$, we have $\rel_{X}(x,x')\neq \rel_Y(y,y')$ or $\rel_Y(y,y') \neq \rel_Z(z,z')$ for all $y,y'\in V(Y)$. Hence, at least one of the tensor legs of each of the summands in the above expression is zero, so that $q_{xz}q_{x'z'}=0$. Lastly, we need to verify that $q_{xz}$ and $q_{x'z'}$ commute whenever $xx'\in E(X)$ and $zz' \in E(Z)$. Indeed, we have:
    \begin{align*}
        q_{xz}q_{x'z'} & = (\sum_{y\in V(Y)} p_{xy} \otimes p_{yz})(\sum_{y'\in V(Y)} p_{x'y'} \otimes p_{y'z'})\\
        & = \sum_{y,y' \in V(Y)} p_{xy} p_{x'y'} \otimes p_{yz}p_{y'z'}\\
        & = \sum_{\substack{y,y' \in V(Y): \\ yy' \in E(Y)}} p_{xy} p_{x'y'} \otimes p_{yz}p_{y'z'}\\
        & = \sum_{\substack{y,y' \in V(Y): \\ yy' \in E(Y)}} p_{x'y'} p_{xy} \otimes p_{y'z'}p_{yz}\\
        & = \sum_{y,y' \in V(Y) } p_{x'y'} p_{xy} \otimes p_{y'z'}p_{yz}\\
        & = q_{x'z'}q_{xz},
    \end{align*}
    where we used that at least one of $p_{xy}p_{x'y'}$ and $p_{yz}p_{y'z'}$ is zero unless $yy'\in E(Y)$ and when $yy'\in E(Y)$, we have $p_{xy}p_{x'y'}=p_{x'y'}p_{xy}$ and $p_{yz}p_{y'z'} = p_{y'z'}p_{yz}$. Hence, $p_{xz} \mapsto q_{xz}$ defines a $\ast$-homomorphism from $\calA(G^{or}(X,Z))$ to the algebraic tensor product of $\calA(G^{or}(X,Y))$ and $\calA(G^{or}(Y,Z))$. 
    
    For $loc$, $q$, and $qc$, tensor the corresponding $*$-homomorphisms in \cref{thm:existence-of-oracularized-strategies}, using the product trace for $qc$. For $qa$, take both strategies in the same tracial ultrapower $\mathcal R^\omega$. The maps $[a_n]\mapsto [a_n\otimes 1]$ and $[b_n]\mapsto [1\otimes b_n]$ give commuting copies in $(\mathcal R\bar\otimes\mathcal R)^\omega\cong\mathcal R^\omega$, so the tensor product of the strategies has the required target. See~\cite[Lemma 6.5]{paulsen2016estimating} for more details on the composition of $qa$ strategies. 
\end{proof}

\section{Homomorphism Indistinguishability}

The main result of this section is establishing a homomorphism indistinguishability characterization of oracularized quantum commuting isomorphism. In particular, we shall show that oracularized $qc$-isomorphism is equivalent to homomorphism indistinguishability over the class of string graphs. 

\subsection{Graph Categories and Bichon's Quantum Automorphism Groups of Graphs}

We characterize the representation category of $\Qut_{\Bic}(X)$ using the graph category $\calS$ from Section~\ref{sec:graph-categories}.
The key observation is that the homomorphism tensor of the edge-swap $\boldsymbol{E}$ in Figure~\ref{fig:edge-swap} encodes Bichon's commutation relations.
For any graph $X$, we have
\begin{align*}
    \boldsymbol{E}_X((x,x'), (y,y')) = \begin{cases}
        1 \text{ if } xx' \in E(X), \ x=y', \text{ and }y = x'\\
        0 \text{ otherwise.}
    \end{cases}  
\end{align*}

\begin{lemma}\label{lem:edge-swap-bichon-commutation}
    Let $X$ be a graph and let $u = [u_{xy}]_{x,y\in V(X)}$ be a magic unitary such that $u A_X = A_X u$. Then, $u$ satisfies Bichon's commutation relations if and only if $u^{\otimes 2} \boldsymbol{E}_{X} = \boldsymbol{E}_X u^{\otimes 2}$.
\end{lemma}
\begin{proof}
    Since $u$ commutes with $A_X$, we have $u_{xy}u_{x'y'} = 0$, whenever $\rel_X(x,x') \neq \rel_X(y,y')$. For an arbitrary $x,y,x',y' \in V(X)$, we have 
    \begin{align*}
    (u^{\otimes 2} \boldsymbol{E}_X)((x,x'), (y,y')) & = \sum_{z,z' \in V(X)}u^{\otimes 2}((x,x'),(z,z')) \boldsymbol{E}_X((z,z'), (y,y')) \\
    & = \sum_{z,z' \in V(X)} u_{xz}u_{x'z'} \boldsymbol{E}_X((z,z'), (y,y')). 
    \end{align*}
    Similarly, we have:
    \begin{align*}
        (\boldsymbol{E}_Xu^{\otimes 2})((x,x'),(y,y')) & = \sum_{z,z'\in V(X)}\boldsymbol{E}_X((x,x'),(z,z')) u^{\otimes 2}((z,z'),(y,y'))\\
        & = \sum_{z,z'\in V(X)}\boldsymbol{E}_X((x,x'),(z,z')) u_{zy}u_{z'y'}\\
    \end{align*}
    The first sum is zero unless $yy'\in E(X)$, since $yy' \notin E(X)$ implies $\boldsymbol{E}_X((z,z'), (y,y')) = 0$. In this case, the second sum also disappears. Indeed, if $yy' \notin E(X)$, we have $u_{zy}u_{z'y'} = 0$, unless $zz'\notin E(X)$. However, when $zz'\notin E(X)$, we have $\boldsymbol{E}_X((x,x'),(z,z')) = 0$. Similarly, we can show that both sums vanish when $xx' \notin E(X)$. 
    
    Hence, we assume that $xx', yy' \in E(X)$ and consider $(u^{\otimes 2} \boldsymbol{E}_X)((x,x'), (y,y'))$, 
    \begin{align*}
        (u^{\otimes 2} \boldsymbol{E}_X)((x,x'), (y,y')) & = \sum_{z,z' \in V(X)} u_{xz}u_{x'z'} \boldsymbol{E}_X((z,z'), (y,y')) \\
        & = \sum_{\substack{z,z' \in V(X):\\ zz'\in E(X)}} u_{xz}u_{x'z'} \boldsymbol{E}_X((z,z'), (y,y')) = u_{xy'}u_{x'y}.
    \end{align*}
    A similar calculation yields:
    \begin{align*}
        (\boldsymbol{E}_Xu^{\otimes 2})((x,x'),(y,y')) & = \sum_{z,z'\in V(X)}\boldsymbol{E}_X((x,x'),(z,z')) u_{zy}u_{z'y'} \\
        & = \sum_{\substack{z,z'\in V(X): \\ zz'\in E(X)}}\boldsymbol{E}_X((x,x'),(z,z')) u_{zy}u_{z'y'} = u_{x'y}u_{xy'}.
    \end{align*}
    Hence, it follows that a magic unitary $u$ commuting with $A_X$ satisfies Bichon's commutation relations if and only if $u^{\otimes 2}$ commutes with $\boldsymbol{E}_X$. 
\end{proof}

We now apply \cref{lem:edge-swap-bichon-commutation} to identify the quantum group associated with $\calS$.

\begin{theorem}\label{thm:characterization-of-qut-bic}
    For any graph $X$, we have $\Qut_{\Bic}(X) \cong \bbO^\calS(X).$
\end{theorem}
\begin{proof}
    Set $\abs{V(X)} = n$. It follows from~\cref{prop:graph-theoretic-universal-presentation} that $C(\bbO^\calS(X))$ is the universal $C^*$-algebra generated by the entries of an orthogonal matrix $u=[u_{xy}]_{x,y\in V(X)}$ satisfying $(\boldsymbol{F}_X\otimes 1)u^{\otimes k} = u^{\otimes l}(\boldsymbol{F}_X\otimes 1)$ for all $
    \boldsymbol{F}\in\calS(l,k)$ $l,k\geq 0)$.

    By \cref{thm:MR-planar-intertwiners} and the resulting identification of $\bbO^\calP(X)$ with $\Qut(X)$, $u = [u_{xy}]_{x,y \in [n]}$ is a magic unitary that commutes with $A_X$ if and only if $(\boldsymbol{F}_X\otimes 1)u^{\otimes k} = u^{\otimes l}(\boldsymbol{F}_X\otimes 1)$ for all $
    \boldsymbol{F}\in\calP(l,k)$, $l,k\geq 0)$. Under the assumption that $u$ is a magic unitary commuting with $A_X$, \cref{lem:edge-swap-bichon-commutation} shows that the intertwiner relation for $\boldsymbol{E}_X$ is equivalent to Bichon's additional commutation relations. Hence,  $C(\bbO^\calS(X))\cong C(\Qut_{\Bic}(X))$. The resulting $*$-isomorphism identifies the fundamental representations, thus giving us the compact quantum matrix group isomorphism $\Qut_{\Bic}(X) \cong \bbO^\calS(X).$
\end{proof}

\subsection{A Homomorphism Indistinguishability Characterization}
\label{sec:homstring}
In this section, we characterize oracularized $qc$-isomorphism by homomorphism indistinguishability over the class $\calS_{\mathrm{cl}}$ from Section~\ref{sec:graph-categories}. We first generalize the notion of \emph{weak isomorphism} from~\cite[full version, Definition~7.2]{MancinskaRoberson}.

\begin{definition}
    Let $X$ and $Y$ be graphs with $\abs{V(X)}=\abs{V(Y)}$ and $\abs{E(X)}=\abs{E(Y)}$. A \emph{weak isomorphism} $\Phi:\bbC^\calS_X\to\bbC^\calS_Y$ is a family of linear bijections $\Phi_{l,k}:\bbC^\calS_X(l,k)\to\bbC^\calS_Y(l,k)$ for $l,k\geq 0$ such that:
    \begin{enumerate}
        \item if $T,T'\in \bbC^\calS_X$, then $\Phi(T \otimes T') = \Phi(T) \otimes \Phi(T')$;
        \item if $T \in \bbC^\calS_X(l,k)$ and $T' \in \bbC^\calS_X(k,m)$, then $\Phi(TT') = \Phi(T)\Phi(T')$;
        \item if $T \in \bbC^\calS_X$, then $\Phi(T^*) = \Phi(T)^*$;
        \item $\Phi(\boldsymbol{m}_X) = \boldsymbol{m}_Y$ and $\Phi(\boldsymbol{\eta}_X) = \boldsymbol{\eta}_Y$;
        \item $\Phi(\boldsymbol{A}_X) = \boldsymbol{A}_Y$ and $\Phi(\boldsymbol{E}_X) = \boldsymbol{E}_Y$.
    \end{enumerate}
\end{definition}

A weak isomorphism sends the tensor of each generator in~\eqref{eq:string-generators} for $X$ to the corresponding tensor for $Y$. Since it preserves tensor products, composition, and adjoints, the same holds for all bilabelled graphs in $\calS$.

\begin{proposition}\label{prop:weak-iso-preserves-graph-tensors}
    If $\Phi:\bbC^\calS_X\to\bbC^\calS_Y$ is a weak isomorphism, then $\Phi(\boldsymbol{S}_X)=\boldsymbol{S}_Y$ for every $\boldsymbol{S}\in\calS$.
\end{proposition}

Now, we can state the main result of this subsection: 

\begin{theorem}\label{thm:-count}
    Let $X$ and $Y$ be graphs with the same number of vertices and edges. The following are equivalent.
    \begin{enumerate}[label = \roman*.]
        \item $X \cong_{qc}^{or} Y$;
        \item There is a weak isomorphism from $\bbC ^\calS_X$ to $\bbC^\calS_Y$; 
        \item $X$ and $Y$ are homomorphism indistinguishable over $\calS_{\mathrm{cl}}$.
    \end{enumerate}
\end{theorem}

The overall proof strategy follows the extension to general graph categories outlined by Seppelt and Spitzer~\cite[Section~7.1]{seppelt2026quantum}. The first implication extends the argument of Man\v{c}inska and Roberson~\cite[full version, Lemma~7.4]{MancinskaRoberson} by including the edge-swap tensor.

\begin{lemma}\label{lem:qiso-implies-weak-iso}
    Let $X$ and $Y$ be graphs with the same numbers of vertices and edges. If $X \cong_{qc}^{or} Y$, then there is a weak isomorphism from $\bbC^\calS_X$ to $\bbC^\calS_Y$.
\end{lemma}
\begin{proof}
    By \cref{cor:oracularized-magic-unitary}, let $p = [p_{xy}]_{x\in V(X), y \in V(Y)}$ be a magic unitary in a unital $C^*$-algebra witnessing $X\cong_{qc}^{or}Y$. Recall that the magic-unitary relations give $\boldsymbol{\eta}_X=p\boldsymbol{\eta}_Y$ and $\boldsymbol{m}_X p^{\otimes 2}=p\boldsymbol{m}_Y$, and that $p$ intertwines $A_X$ and $A_Y$. Moreover, by the same calculation as in \cref{lem:edge-swap-bichon-commutation}, we have $\boldsymbol{E}_X p^{\otimes 2}=p^{\otimes 2}\boldsymbol{E}_Y$. Indeed, if both pairs are edges, the products agree by the edge commutation relations, and if just one pair is an edge, the product on that side vanishes by adjacency preservation.

   For $T \in \bbC^\calS_X(l,k)$, we define $\Phi(T)$ to be the matrix satisfying
    \begin{equation}\label{eq:oracularized-hom-tensor-intertwining}
        T p^{\otimes k} = p^{\otimes l} \Phi(T).
    \end{equation}
    Since $p^{\otimes l}$ is unitary, this matrix is uniquely determined. By the relations above, $\Phi(\boldsymbol{S}_X)=\boldsymbol{S}_Y$ for each generator $\boldsymbol{S}$ in~\eqref{eq:string-generators}. To show that $\Phi$ maps $\bbC^\calS_X$ to $\bbC^\calS_Y$, it thus suffices to show that it respects the operations $\circ,\otimes,\ast$.

    Let $T \in \bbC^\calS_X(l,k)$ and $T' \in \bbC^\calS_X(l',k')$. Then, we have:
    \begin{align*}
        (T\otimes T')p^{\otimes(k+k')} & = (T \otimes T')(p^{\otimes k} \otimes p^{\otimes k'})\\
        & = (T p^{\otimes k} \otimes T' p^{\otimes k'})\\
        & = (p^{\otimes l}\Phi(T) \otimes p^{\otimes l'}\Phi(T'))\\
        & = p^{\otimes(l+l')}(\Phi(T)\otimes\Phi(T')).
    \end{align*}
    Similarly, if $T \in \bbC^\calS_X(l,k)$ and $T' \in \bbC^\calS_X(k,m)$, then
    \begin{align*}
        TT'p^{\otimes m} = T p^{\otimes k}\Phi(T') = p^{\otimes l}\Phi(T)\Phi(T').
    \end{align*}
    Lastly, taking adjoints in $Tp_k=p_l\Phi(T)$ gives ${p^{\otimes k}}^*T^*=\Phi(T)^*{p^{\otimes l}}^*$. Multiplying by $p^{\otimes k}$ from the left and $p^{\otimes l}$ from the right, we get $T^*p^{\otimes l}=p^{\otimes k}\Phi(T)^*$ as required. Hence $\Phi(\boldsymbol{S}_X)=\boldsymbol{S}_Y$ for all $\boldsymbol{S}\in\calS$, including the empty diagram since $p^{\otimes 0}=1$. Since the homomorphism tensors span the intertwiner spaces, $\Phi$ is surjective. Injectivity follows from unitarity, thus establishing that $\Phi$ is a weak isomorphism.
\end{proof}

Next, we show that if there is a weak isomorphism from $\bbC^\calS_X$ to $\bbC^\calS_Y$, then $X$ and $Y$ are homomorphism indistinguishable over $\calS_{\mathrm{cl}}$. First, we need some intermediate results:

\begin{lemma}\label{lem:weak-iso-implies-homind}
    Let $X, Y$ be two graphs with $\abs{V(X)} = \abs{V(Y)}$ and $\abs{E(X)} = \abs{E(Y)}$, and let $\Phi: \bbC^\calS_X \to \bbC^\calS_Y$ be a weak isomorphism. Then $X$ and $Y$ are homomorphism indistinguishable over $\calS_{\mathrm{cl}}$.
\end{lemma}
\begin{proof}
    For the cup $\boldsymbol{c}\in\calS(2,0)$ we have $\boldsymbol{c}_X^*\boldsymbol{c}_X=\boldsymbol{c}_Y^*\boldsymbol{c}_Y=n$, where $n=\abs{V(X)}=\abs{V(Y)}$. Hence $n\Phi(1)=\Phi(\boldsymbol{c}_X^*\boldsymbol{c}_X)=\boldsymbol{c}_Y^*\boldsymbol{c}_Y=n$, so that $\Phi(1)=1$.

    Since $\Phi$ is linear, it follows that $\Phi$ is the identity on $\bbC^\calS_X(0,0)=\bbC$. In particular, for any $\boldsymbol{S}=(S,(),())\in\calS(0,0)$, we have $\Phi(\boldsymbol{S}_X)=\boldsymbol{S}_Y$, which implies $\boldsymbol{S}_X=\boldsymbol{S}_Y$. Since these scalars are the corresponding homomorphism counts, $X$ and $Y$ are homomorphism indistinguishable over $\calS_{\mathrm{cl}}$.
\end{proof}

\begin{proposition}[{\cite[Lemma 45]{seppelt2026quantum}}]\label{lem:inner-product}
    For a graph $X$ and all $k,l\geq 0$, there is an inner product on $\bbC^\calS_X(l,k)$ defined in terms of $\boldsymbol{I}$ and $\boldsymbol{c}$.
\end{proposition}
\begin{proof}
    Let us define $\boldsymbol{B}_k$ to be a $(2k,0)$-bilabelled graph comprised of $k$ nested copies of $\boldsymbol{c}$. More precisely, for $k\geq 1$, let
    \[
        \widetilde{\boldsymbol{B}}_k=\boldsymbol{I}^{\otimes(k-1)}\otimes\boldsymbol{c}\otimes\boldsymbol{I}^{\otimes(k-1)}\in\calS(2k,2k-2).
    \]
    Then $\boldsymbol{B}_k=\widetilde{\boldsymbol{B}}_k\circ\cdots\circ\widetilde{\boldsymbol{B}}_1$, with $\boldsymbol{B}_0$ the empty $(0,0)$-bilabelled graph. Write $B_{k,X}=(\boldsymbol{B}_k)_X$ and let $I$ be the identity on $H_X$. For $T_1,T_2\in\bbC^\calS_X(l,k)$, we define
    \[
        \braket{T_1,T_2}=B_{k,X}^*(I^{\otimes k}\otimes T_1^*T_2)B_{k,X}.
    \]

    It is easy to verify that $\braket{T_1, T_2}$ as defined above is an inner product that is conjugate linear in the first variable and linear in the second variable.
\end{proof}

Note that when $\boldsymbol{S},\boldsymbol{S}'\in\calS(l,k)$,
\[
    \boldsymbol{B}_k^*\circ\bigl(\boldsymbol{I}^{\otimes k}\otimes(\boldsymbol{S}^*\circ\boldsymbol{S}')\bigr)\circ\boldsymbol{B}_k
\]
is a bilabelled graph in $\calS(0,0)$. We shall denote its underlying graph by $\braket{\boldsymbol{S},\boldsymbol{S}'}$. By the identities for homomorphism tensors in Section~\ref{sec:bilabelled-graphs}, we have
\[
    \abs{\hom(\braket{\boldsymbol{S},\boldsymbol{S}'},X)}=\braket{\boldsymbol{S}_X,\boldsymbol{S}'_X}.
\]

We state the next result without a proof:

\begin{proposition}[{\cite[Lemma 2.4.3]{Seppelt2024homomorphism}}]\label{lem:existence-of-unitary}
    Let $V$ and $W$ be finite-dimensional complex inner-product spaces. Let $I$ be a possibly infinite set and let $(v_i)_{i\in I}$ and $(w_i)_{i\in I}$ be two families of vectors in $V$ and $W$, respectively, such that
    \begin{enumerate}
        \item $\mathrm{span} \{v_i\}_{i \in I} = V$,
        \item $\mathrm{span} \{w_i\}_{i \in I} = W$, and
        \item $\braket{v_i, v_j} = \braket{w_i, w_j}$ for all $i,j \in I$.
    \end{enumerate}
    Then, there exists a unitary linear map $\Phi: V \to W$ such that $\Phi(v_i) = w_i$ for all $i \in I$.
\end{proposition}

Now, we are ready to prove that homomorphism indistinguishability over $\calS_{\mathrm{cl}}$ implies the existence of a weak isomorphism, following~\cite[Lemma 46]{seppelt2026quantum}.

\begin{lemma}\label{lem:qiso-from-hom-ind}
    Let $X$ and $Y$ be graphs with $\abs{V(X)}=\abs{V(Y)}$ and $\abs{E(X)}=\abs{E(Y)}$ that are homomorphism indistinguishable over $\calS_{\mathrm{cl}}$. Then there is a weak isomorphism from $\bbC^\calS_X$ to $\bbC^\calS_Y$.
\end{lemma}
\begin{proof}
    For any $k,l\geq 0$, the homomorphisms tensors $\{\boldsymbol{S}_X\}_{\boldsymbol{S}\in\calS(l,k)}$ and $\{\boldsymbol{S}_Y\}_{\boldsymbol{S}\in\calS(l,k)}$ span $\bbC^\calS_X(l,k)$ and $\bbC^\calS_Y(l,k)$, respectively. The counts agree for all members of $\calS(0,0)$, since a graph with a loop has no homomorphisms into a simple graph. Thus, for any $\boldsymbol{S},\boldsymbol{S}'\in\calS(l,k)$, we have
    \begin{align*}
        \braket{\boldsymbol{S}_X,\boldsymbol{S}'_X} &= \abs{\hom(\braket{\boldsymbol{S},\boldsymbol{S}'},X)}\\
        &= \abs{\hom(\braket{\boldsymbol{S},\boldsymbol{S}'},Y)}\\
        &= \braket{\boldsymbol{S}_Y,\boldsymbol{S}'_Y}.
    \end{align*}
    Hence, it follows from~\cref{lem:existence-of-unitary} that there is a unitary linear map $\Phi_{l,k}: \bbC^\calS_X(l,k)\to\bbC^\calS_Y(l,k)$ taking $\boldsymbol{S}_X$ to $\boldsymbol{S}_Y$ for every $\boldsymbol{S}\in\calS(l,k)$.

    We define the map $\Phi$ by its restrictions $\Phi_{l,k}$ and prove that it is a weak isomorphism. For $\boldsymbol{S}\in\calS(l,k)$ and $\boldsymbol{S}'\in\calS(l',k')$, we have
    \[
        \Phi(\boldsymbol{S}_X\otimes\boldsymbol{S}'_X)=\Phi((\boldsymbol{S}\otimes\boldsymbol{S}')_X)=(\boldsymbol{S}\otimes\boldsymbol{S}')_Y=\boldsymbol{S}_Y\otimes\boldsymbol{S}'_Y.
    \]
    Similarly, for $\boldsymbol{S}\in\calS(l,k)$ and $\boldsymbol{S}'\in\calS(k,m)$, we have
    \[
        \Phi(\boldsymbol{S}_X\boldsymbol{S}'_X)=\Phi((\boldsymbol{S}\circ\boldsymbol{S}')_X)=(\boldsymbol{S}\circ\boldsymbol{S}')_Y=\boldsymbol{S}_Y\boldsymbol{S}'_Y.
    \]
    Lastly, for an arbitrary $\boldsymbol{S}\in\calS$, we have $\Phi(\boldsymbol{S}_X)^*=\boldsymbol{S}_Y^*=(\boldsymbol{S}^*)_Y=\Phi((\boldsymbol{S}^*)_X)$. Since the homomorphism tensors span the intertwiner spaces, these identities extend to all morphisms. The conditions on the generators follow from $\Phi(\boldsymbol{S}_X)=\boldsymbol{S}_Y$, so $\Phi$ is a weak isomorphism.
\end{proof}

Finally, we will prove that the existence of a weak isomorphism $\Phi: \bbC^\calS_X \to \bbC^\calS_Y$ implies the existence of an oracularized quantum isomorphism between $X$ and $Y$. In order to do so, we introduce some more category theoretic machinery.

\begin{definition}[{\cite[Section 2.1]{neshveyev2013compact}}]
    Let $\calC,\calC'$ be strict $C^*$-tensor categories. A \emph{tensor functor} $F: \calC \to \calC'$ comes with an isomorphism $F_0:\boldsymbol{1}'\to F(\boldsymbol{1})$ and natural isomorphisms $F_2(U,V):F(U)\otimes F(V)\to F(U\otimes V)$ such that
    \begin{enumerate}
        \item $F$ restricts to a linear map from $\Mor(U,V)$ to $\Mor(F(U),F(V))$ for all objects $U,V\in\calC$, and
        \item for all objects $U,V,W$, we have
        \begin{align*}
            F_2(U\otimes V,W)(F_2(U,V)\otimes 1_{F(W)})
            &=F_2(U,V\otimes W)(1_{F(U)}\otimes F_2(V,W)),\\
            F_2(\boldsymbol{1},U)(F_0\otimes 1_{F(U)})
            &=1_{F(U)}=F_2(U,\boldsymbol{1})(1_{F(U)}\otimes F_0).
        \end{align*}
    \end{enumerate}
    We shall say that $F$ is \emph{unitary} if it preserves adjoints and its structure maps $F_0$ and $F_2$ are unitary.

    We say that two compact quantum groups $\bbG$, $\bbH$ are \emph{unitarily monoidally equivalent} if there exists a unitary tensor functor $F: \Rep(\bbG) \to \Rep(\bbH)$ that is fully faithful (bijective on morphism spaces) and essentially surjective (surjective on objects up to isomorphism).
\end{definition}

The extension argument of~\cite[Lemma 54]{seppelt2026quantum} also applies to our weak isomorphisms.

\begin{lemma}\label{lem:weak-iso-implies-mon-equi}
    Let $\Phi: \bbC^{\calS}_X \to \bbC^\calS_Y$ be a weak isomorphism. Then, there is a unitary monoidal equivalence $F: \Rep(\Qut_{\Bic}(X)) \to \Rep(\Qut_{\Bic}(Y))$ that extends $\Phi$. Writing $u_X$ and $u_Y$ for the fundamental representations, we may choose $F(u_X^{\otimes k})=u_Y^{\otimes k}$ for all $k\geq 0$, with identity tensor structure maps on these powers.
\end{lemma}

Next, we use the extension of $\Phi$ to obtain a $C^*$-algebra with a tracial state and a magic unitary satisfying the relations of $\calA(G^{or}(X,Y))$. Before we do so, we introduce the notion of a \emph{unitary fiber functor} on a rigid $C^*$-tensor category.

A \emph{unitary fiber functor} is a faithful unitary tensor functor into $\mathrm{fdHilb}$, the category of finite-dimensional Hilbert spaces and linear maps. Given a quantum group $\bbG$ and its representation category $\Rep(\bbG)$, we define the fiber functor $F_{\bbG}$ to be the forgetful functor that maps objects to their corresponding Hilbert spaces and is the identity on morphisms. Its structure maps are the canonical identifications.

If there is a unitary monoidal equivalence $F: \Rep(\bbG) \to \Rep(\bbH)$, then one can compose $F_{\bbH}\circ F$ to obtain another fiber functor on $\Rep(\bbG)$. When a $C^*$-tensor category admits two fiber functors, they are linked by a $C^*$-algebra as follows.

\begin{theorem}[{\cite[Theorem 2.3.11]{neshveyev2013compact}}]\label{thm:linking-algebra}
    Let $\calC$ be a strict $C^*$-tensor category with duals and $E,F:\calC\to\mathrm{fdHilb}$ be two unitary fiber functors with their unit maps identified with the identity of $\bbC$. The linking $*$-algebra admits a nonzero unital $C^*$-completion $\calZ$. For every object $U\in\calC$ there is a unitary matrix $X^U\in\calZ\otimes B(E(U),F(U))$ such that
    \begin{enumerate}[label = \roman*.]
        \item if $T \in \Mor(U,V)$, then $(1 \otimes F(T))X^U = X^V(1\otimes E(T))$;
        \item $(1\otimes F_2) X_{12}^U X_{13}^V = X^{U \otimes V}(1 \otimes E_2)$;
        \item if $(R,\overline{R})$ is a solution of the conjugate equations for $U$ and $\overline{U}$, then
        \[
            (X_{12}^U)^*(1\otimes F_2^*F(\overline{R}))=X_{13}^{\overline{U}}(1\otimes E_2^*E(\overline{R})).
        \]
    \end{enumerate}
\end{theorem}

Now we are ready to prove that the existence of a weak isomorphism between $\bbC^\calS_X$ and $\bbC^{\calS}_Y$ implies the existence of an oracularized qc isomorphism between $X$ and $Y$:

\begin{lemma}\label{lem:weak-iso-implies-qiso}
    Let $X$ and $Y$ be graphs with $\abs{V(X)}=\abs{V(Y)}$ and $\abs{E(X)}=\abs{E(Y)}$. If there is a weak isomorphism $\Phi:\bbC^\calS_X\to\bbC^\calS_Y$, then $X\cong_{qc}^{or}Y$.
\end{lemma}
\begin{proof}
	It follows from~\cref{lem:weak-iso-implies-mon-equi} that $\Phi$ extends to a monoidal equivalence $F$ from $\Rep(\bbG)$ to $\Rep(\bbH)$, where $\bbG=\Qut_{\Bic}(X)$ and $\bbH=\Qut_{\Bic}(Y)$. Thus $F_{\bbH}\circ F$ and $F_{\bbG}$ define two fiber functors on $\Rep(\bbG)$. By an application of~\cref{thm:linking-algebra}, we get a linking $*$-algebra $\pol(\calZ)$, which is the $\pol(\bbG)$-$\pol(\bbH)$ bi-Galois object equipped with its bi-invariant state $\omega$~\cites[Section~2.3, before Theorem~2.3.11]{neshveyev2013compact}[Theorem~3.16 and the discussion following it]{brannan2020bigalois}.
    We take $\calZ$ to be its GNS completion with respect to $\omega$. Both $\bbG$ and $\bbH$ are of Kac type, so that $\omega$ is a tracial state~\cite[Theorem~3.15(3)]{brannan2020bigalois}.

    In particular, for each power $u^{\otimes k}$ of the fundamental representation of $\bbG$, there is a unitary $Z_k\in\calZ\otimes B(H_Y^{\otimes k},H_X^{\otimes k})$ such that for any $T\in\Mor(u^{\otimes k},u^{\otimes l})=\bbC^\calS_X(l,k)$, one has
    \[
        (1\otimes T)Z_k=Z_l(1\otimes\Phi(T)).
    \]
    Since the structure maps on the tensor powers are the identity, it follows from~\cref{thm:linking-algebra}(ii) that $Z_{k+l}=(Z_k)_{12}(Z_l)_{13}$ in the tensor leg notation. Now, let us fix $Z=Z_1$. Then $Z_k=Z^{\otimes k}$, where $Z^{\otimes k}$ is the ordered tensor power.

    The cup relation gives $ZZ^{\mathsf T}=I$, so unitarity makes the entries of $Z$ self-adjoint. For the planar generators in~\cref{thm:MR-planar-intertwiners}, the relations for $\boldsymbol{m}$, $\boldsymbol{\eta}$, and $\boldsymbol{\eta}^*$ give idempotence and the row and column sums, so $Z$ is a magic unitary. The relation for $\boldsymbol{A}$ gives $A_XZ=ZA_Y$. The edge-swap relation gives Bichon's commutation relations by the calculation in the proof of~\cref{lem:qiso-implies-weak-iso}. Hence $X\cong_{qc}^{or}Y$ by~\cref{cor:oracularized-magic-unitary}.
\end{proof}

\begin{proof}[Proof of \cref{thm:-count}]
    The implications \textup{(i)} $\Rightarrow$ \textup{(ii)} and \textup{(ii)} $\Rightarrow$ \textup{(iii)} are \cref{lem:qiso-implies-weak-iso,lem:weak-iso-implies-homind}, respectively. For the converse, \cref{lem:qiso-from-hom-ind} gives \textup{(iii)} $\Rightarrow$ \textup{(ii)}, and \cref{lem:weak-iso-implies-qiso} gives \textup{(ii)} $\Rightarrow$ \textup{(i)}.
\end{proof}

\Needspace{8\baselineskip}
\subsection{String Graphs}\label{sec:string-graphs}

A \emph{curve} in the plane is the image of a continuous map
from~$[0,1]$ into~$\mathbb R^2$. The map need not be injective.
A \emph{string representation} of a graph~$F$
is a family~$(\gamma_v)_{v\in V(F)}$ of curves in the plane
such that, for distinct vertices~$v,w$,
\[
    \gamma_v\cap\gamma_w\ne\varnothing
    \quad\Longleftrightarrow\quad vw\in E(F).
\]
A graph admitting such a representation is a \emph{string graph}.
We denote the class of string graphs by~$\mathsf{STRING}$.
The empty family represents the graph with no vertices.

\Needspace{6\baselineskip}
\begin{theorem}\label{thm:stringcategory}
    The underlying graphs of loopless members of~$\calS(0,0)$
    are precisely the string graphs:
    \[
        \calS_{\mathrm{cl}}=\mathsf{STRING}.
    \]
\end{theorem}
\begin{proof}
    The empty graph corresponds to the empty tensor product and the empty family of curves.

    \emph{Constructing a string representation.}
    Draw a loopless $(F,(),())\in\calS(0,0)$ as a network of boxes for the four
    generators in~\eqref{eq:string-generators}, their transposes, and identities
    (see Figure~\ref{fig:special-bilabelled-graphs}).
    Since composition matches boundary positions in left-to-right order,
    the wires between boxes can be drawn without crossings.
    Within each box, we represent the vertices by connected sets of different colors.
    \begin{enumerate}[label=(\roman*)]
        \item For~$\boldsymbol{I}$, join the input to the output by a segment.
        For~$\boldsymbol{\eta}$, join an interior point to the output.
        Reflect the latter segment for~$\boldsymbol{\eta}^*$.
        \item For~$\boldsymbol{m}$, join the two inputs and the output
        to one interior point using three line segments.
        Their union represents the single vertex.
        Reflect this drawing for~$\boldsymbol{m}^*$.
        \item For~$\boldsymbol{A}$, join the input and output to a common interior point.
        The two segments represent distinct vertices, and their common endpoint records the edge.
        \item For~$\boldsymbol{E}$, join each input to the diagonally opposite
        output by a line segment. The two segments represent distinct vertices,
        and their crossing records the edge between them.
    \end{enumerate}
    \begin{center}
        \input{figures/string_networks}
    \end{center}
    The boxes are disjoint.
    The connecting wires are polygonal and pairwise disjoint.
    They meet the boxes only at the prescribed boundary positions.
    Within each box, the only intersections are those described above.

    Treat each box as a separate copy of its bilabelled graph.
    The connecting wires determine which vertices are identified.
    The resulting equivalence classes are the vertices of~$F$.
    For each~$v\in V(F)$, let~$R_v$ be the union of the sets
    representing vertices in its class and the wires joining them.
    Contacts inside~$\boldsymbol{A}$- and~$\boldsymbol{E}$-boxes
    do not identify vertices.

    Each local vertex is represented by a connected set.
    The wires connect all sets belonging to the same class.
    Thus each~$R_v$ is a nonempty connected finite union of line segments.
    Vertices that lose all boundary labels remain in the graph
    and keep their sets.

    Composition merges parallel edges and keeps loops.
    Since~$F$ is loopless, the endpoints of an edge in any box
    remain in different vertex classes.
    For distinct~$v,w\in V(F)$, the sets~$R_v$ and~$R_w$
    can meet only inside an~$\boldsymbol{A}$- or
    $\boldsymbol{E}$-box.
    Such a meeting records the edge~$vw$.
    Conversely, every edge of~$F$ comes from one of these boxes
    and gives such a meeting.
    Hence
    \[
        R_v\cap R_w\ne\varnothing
        \quad\Longleftrightarrow\quad vw\in E(F).
    \]
    After subdividing its segments, view each~$R_v$ as a finite
    connected graph embedded in the plane.
    Double every edge and take an Euler tour.
    This tour traces all of~$R_v$ and gives a continuous map
    from~$[0,1]$ onto~$R_v$.
    If~$R_v$ is a single point, use a constant map.
    Thus the sets~$(R_v)_{v\in V(F)}$ form a string representation
    of~$F$.
    This proves~$\calS_{\mathrm{cl}}\subseteq\mathsf{STRING}$.
    Figure~\ref{fig:string-k33} illustrates this construction for~$K_{3,3}$.
    \begin{figure}[htbp]
        \centering
        \input{figures/string_k33}
        \[
            \begin{gathered}
                (\boldsymbol{\eta}^*)^{\otimes6}
                \circ\boldsymbol{X}\circ\boldsymbol{Y}
                \circ\boldsymbol{E}^{\otimes3}
                \circ\boldsymbol{Y}\circ\boldsymbol{X}
                \circ\boldsymbol{\eta}^{\otimes6}=(K_{3,3},(),()),
                \\[3pt]
                \boldsymbol{X}=\boldsymbol{I}^{\otimes2}
                \otimes\boldsymbol{E}\otimes\boldsymbol{I}^{\otimes2},
                \qquad
                \boldsymbol{Y}=\boldsymbol{I}\otimes\boldsymbol{E}^{\otimes2}
                \otimes\boldsymbol{I}.
            \end{gathered}
        \]
        \caption{A bilabelled construction of $K_{3,3}$ and its string representation.
        Read both diagrams from bottom to top.
        In (a), dots are vertex copies, solid lines are edges,
        and dashed wires show which copies are identified.
        The bottom $\boldsymbol{\eta}$-boxes create six vertices.
        Each $\boldsymbol{E}$-box adds an edge.
        The top $\boldsymbol{\eta}^*$-boxes remove the boundary labels.
        In (b), the colored curves form a string representation.}
        \label{fig:string-k33}
    \end{figure}

    \emph{Constructing a $(0,0)$-bilabelled graph.}
    Let~$F$ be a string graph.
    By Lemma~A.1 and its proof in Janson and Uzzell~\cite{JansonUzzell},
    we may choose a representation by simple polygonal curves.
    Here a curve is \emph{simple} if it admits an injective
    continuous parametrization by~$[0,1]$.
    Every intersection is a proper crossing of exactly two curves.
    No crossing lies at an endpoint or a bend.

    A \emph{bend} is a common endpoint of two consecutive,
    noncollinear segments of the same curve.
    Call the curve endpoints, bends, and crossings \emph{events}.
    Rotate the representation so that no segment is horizontal
    and all events have distinct $y$-coordinates.
    Only finitely many rotation angles are forbidden.
    We sweep the horizontal line $y=t$ from bottom to top, in order of increasing $t$.
    Place a horizontal line between each pair of consecutive
    event heights.
    Add one line below and one above the whole representation.
    Each strip between successive lines contains exactly one event.
    For each strip, the intersections with the lower line give its inputs
    and those with the upper line give its outputs, both in left-to-right order.
    Several positions may belong to the same string.

    Between event heights, each piece of a string is monotone
    in height.
    These pieces keep their left-to-right order.
    We represent them by identity wires.
    At each event, use the following local diagram:
    \begin{enumerate}[label=(\roman*)]
        \item At an endpoint where the curve extends upward,
        one boundary position appears.
        Use~$\boldsymbol{\eta}$.
        At an endpoint approached from below, one position disappears.
        Use~$\boldsymbol{\eta}^*$.
        \item At a bend that is a local minimum, two consecutive
        positions belonging to the same string appear.
        Use the cup~$\boldsymbol{c}$.
        At a bend that is a local maximum, two consecutive
        positions belonging to the same string disappear.
        Use the cap~$\boldsymbol{c}^*$.
        In both cases, the two labels refer to a single vertex.
        \item At a crossing, two pieces of distinct strings
        exchange their left-to-right order.
        Their boundary positions are consecutive.
        Use~$\boldsymbol{E}$.
        Its reversed boundary order records how the curves continue.
        Its edge records the intersection of the two strings.
        \item At a bend that is not a local extremum, the curve
        passes from the lower boundary of the strip to the upper one.
        Use~$\boldsymbol{I}$.
    \end{enumerate}
    At each extremum or crossing, a small disc around the event
    meets only the incident segments.
    Thus the two curve pieces give consecutive positions on nearby
    horizontal lines wherever both are present.
    No other event occurs before the relevant boundary of the strip.
    Their positions are therefore consecutive on that boundary.

    Number the strips~$1,\ldots,N$ from bottom to top.
    Strip~$j$ is represented by the bilabelled graph
    \[
        \boldsymbol{D}_j
        =\boldsymbol{I}^{\otimes r_j}
         \otimes\boldsymbol{g}_j
         \otimes\boldsymbol{I}^{\otimes s_j},
        \qquad
        \boldsymbol{g}_j\in
        \{\boldsymbol{\eta},\boldsymbol{\eta}^*,
          \boldsymbol{c},\boldsymbol{c}^*,
          \boldsymbol{E},\boldsymbol{I}\}.
    \]
    Here~$r_j$ and~$s_j$ count the unaffected boundary positions to the left
    and right of the event.
    Each~$\boldsymbol{D}_j$ belongs to~$\calS$.
    The boundary sizes match in consecutive strips.
    The lowest and highest lines meet no string.
    Composing the strips from bottom to top therefore gives
    \[
        \boldsymbol{D}
        =\boldsymbol{D}_N\circ\cdots\circ\boldsymbol{D}_1
        \in\calS(0,0).
    \]
    Figure~\ref{fig:string-sweep} illustrates this construction
    for a two-string representation of~$K_2$.
    \begin{figure}[htbp]
        \centering
        \input{figures/string_sweep}
        \[
            \boldsymbol{D}_8\circ\cdots\circ\boldsymbol{D}_1
            =(K_2,(),()).
        \]
        \caption{Sweeping a string representation of $K_2$ from bottom to top.
        The horizontal lines separate the events.
        Each strip gives the indicated bilabelled graph $\boldsymbol{D}_j$.
        In (b), dashed wires show identifications and solid lines are edges.
        The cap identifies two copies of the blue vertex.
        The two recorded edges then merge.}
        \label{fig:string-sweep}
    \end{figure}

    \Needspace{5\baselineskip}
    We now identify the vertices of~$\boldsymbol{D}$.
    Assign each local vertex to the original string it represents.
    Every identification joins copies assigned to the same string.
    Conversely, following a string from one endpoint to the other
    joins all its local vertex copies.
    Identity wires and~$\boldsymbol{E}$-boxes preserve continuation.
    Cups and caps join the two pieces at local extrema.
    Thus the vertices of~$\boldsymbol{D}$ are in bijection
    with the original strings.

    Different pieces of one string may give distinct vertices
    during the sweep.
    The full composition identifies them.
    Strings with no crossings also give vertices.
    These vertices remain after their boundary labels disappear.

    Only the~$\boldsymbol{E}$-boxes contribute edges.
    Each records a crossing of two distinct strings, so no edge
    becomes a loop.
    Repeated crossings of the same pair give parallel edges,
    which composition merges.
    Two vertices of~$\boldsymbol{D}$ are therefore adjacent
    exactly when their strings meet.
    Its underlying graph is isomorphic to~$F$.
    This proves~$\mathsf{STRING}\subseteq\calS_{\mathrm{cl}}$.
\end{proof}

For simple targets, equality of homomorphism counts over $\calS(0,0)$ is equivalent to equality over all string graphs, since looped diagrams contribute zero. Together with \cref{thm:-count}, this proves \cref{thm:main-result-informal}.

\section{Undecidability of Oracularized Quantum Isomorphism}
In this section, we prove that for $t \in \{qc,q\}$, deciding $ X \cong^{or}_{t} Y$ for a pair of finite input graphs $X,Y$ is undecidable.
The proof is similar to the proof for the undecidability of non-oracularized quantum isomorphism given in~\cite{AtseriasMancinksaEtAl}. 
Namely, we reduce binary linear system games~\cite{CleveLiuSlofstra} into the non-local oracularized isomorphism game on a pair of bipartite graphs.
However, in our case, we will first construct colored bipartite graphs, similar to the graph constructed in~\cite{vanDobbendeBruynRobersonSchmidt}, in order to model the Bichon commutation relations. 
Since our goal is to prove the undecidability of the relations $\cong^{or}_{t}$  over graphs rather than colored graphs, we employ a color-removal method to prove the final statement.

\subsection{Binary linear constraint system games}
We reduce from the problem of finding operator solutions to a binary linear constraint system (LCS).
This problem was introduced in~\cite{CleveMittal}.
A binary LCS is a set $\calM$ of $m$ linear equations $\{e_1,\dots,e_m\}$ over $\FTwo$ with $n$ variables $\{x_1,\dots,x_n\}$. 
Let $\Vars(e_i)$ denote the set of variables of $e_i$ and assume that $e_i$ is of the form $b_i = \sum_{x_j \in \Vars(e_i)} x_j$.
Finding satisfying solutions $x \in \FTwo^{n}$, can be phrased as a non-local game where Verifier sends an equation $e_i$ to Alice who responds with a satisfying assignment $\alpha\colon \Vars(e_i) \rightarrow \FTwo$, and a variable $y \in \{x_1,\dots,x_n\}$ to Bob who responds with a value $b \in \FTwo$. 
At the end of the game, Alice and Bob win if the assignments Alice chose were consistent with Bob's choice of values.

We use the operator-solution characterizations of perfect strategies in binary LCS games from~\cite[Theorems 4 and 5]{CleveLiuSlofstra}.
\begin{definition}
\label{def:operator-solution}
For a binary LCS $\calM$, let $\mathscr L(\calM)$ be the universal unital complex $*$-algebra generated by $z_1,\dots,z_n$ subject to the relations
\begin{equation}
\label{eq:operator-sol-inv}
z_j=z_j^*,\quad z_j^2=1; \text { for } \!1\le j\le n,
\end{equation}
\begin{equation}
\label{eq:operator-sol-comm}
 [z_j,z_k] = 0 \text{ if } x_j,x_k \in \Vars(e_i), \text{and} 
\end{equation}
\begin{equation}
\label{eq:operator-sol-prod}
\displaystyle\prod_{x_j\in \Vars(e_i)}z_j=(-1)^{b_i}1; \quad \text{if } e_i \text{ is } b_i = \sum \limits_{x_j \in \Vars(e_i)} x_j
\end{equation}
A $qc$-operator solution is a unital $*$-homomorphism $\mathscr L(\calM)\to B(\calH)$ with $\calH\ne0$. It is a $q$-operator solution if $\dim\calH<\infty$, and a $loc$-operator solution if $\dim\calH=1$.
\end{definition}
After unused variables are discarded, $\mathscr L(\calM)$ is the game algebra of the synchronous LCS game by \cite[Theorem~4.1]{Goldberg}.
\subsection{The Reduction}
\label{sec:reduction}
The reduction will proceed by first reducing binary LCS solutions to isomorphism on colored graphs.
Thus, we need to extend the notion of oracularized quantum isomorphism to colored graphs.
In the colored game, a vertex question must receive a vertex answer of the same color, in addition to the rules of $G^{or}(X,Y)$. Thus $\calA(G_{\mathrm{col}}^{or}(X,Y))$ is the quotient of $\calA(G^{or}(X,Y))$ by the $*$-ideal generated by $u_{xy}$ with $c(x)\ne c(y)$, where $c$ is the common color map on $V(X)\sqcup V(Y)$. For $t\in\{loc,q,qc\}$, write $X\cong^{or}_{t,col}Y$ if the colored game has a perfect $t$-strategy.

Let $\calM$ be a binary LCS with variables $\{x_1,\dots,x_n\}$ and equations $\{e_1,\dots,e_m\}$, we define the colored graph $X(\calM)$:
\begin{enumerate}
\item For each variable $x_j$, we introduce a new color class with two vertices $v_{j,0},v_{j,1}$. 
\item For each equation $e_i$, we introduce a new color class with vertices $e_{i,\alpha}$ for each satisfying assignment of $\alpha\colon \mathsf{Vars}(e_i) \rightarrow \mathbb{Z}_2$ of $e_i$.
\item Join $e_{i,\alpha}$ to $v_{j,s}$ precisely when $x_j \in \Vars(e_i)$ and $\alpha(x_j) = s$. 
\item Create two adjacent anchor vertices $a_{v}$ and $a_{e}$ with distinct color classes. 
Join $a_{v}$ with all the variable vertices $v_{j,s}$ and $a_{e}$ with all the equation vertices $e_{i,\alpha}$.
These anchor vertices ensure that $X(\calM)$ is connected.
\end{enumerate}
With the exception of the anchor vertices, the graph $X(\calM)$ we use for this construction was introduced as~\cite[Definition 3.4]{vanDobbendeBruynRobersonSchmidt}.

For every binary LCS $\calM$, we consider its \emph{homogenization} $\calM_{0}$ which sets the constant side of every equation to $0$, i.e.\ for every equation $e_i$ of $\calM$, $\calM_0$ has equation $0 = \sum_{x_j \in \Vars(e_i)} x_j$. 
The pair of input graphs we produce from $\calM$ for our reduction are the colored graphs $X(\calM)$ and $X(\calM_0)$ which use the same color set generated from the variable/equation labels.
To prevent some non-trivialities in our reduction, we may assume that each variable occurs and every equation has nonempty support. 
We can can accomplish this by deleting unused variables and tautologies, e.g.\ $0=0$. 
If $0=1$ occurs, replace the system by $x=0,\ x=1$, which has no operator solution on a nonzero Hilbert space. 
Each remaining row of support size $k$ has $2^{k-1}$ assignments for either parity, so the two graphs have the same numbers of vertices and edges.

For the reduction from~\cite{AtseriasMancinksaEtAl} used in the non-oracular case, a similar pair of graphs was constructed with the equation vertices $e_{i,\alpha}$, but with no variable vertices. 
There, edges $e_{i,\alpha} \sim e_{j,\beta}$ were added to express inconsistencies between assignments $\alpha$ and $\beta$ which share a common variable.
By contrast, our construction allows us to conclude the commutation relations from the color class and pairwise orthogonality condition.

In order to produce entries in the magic unitary $u$ from an operator $t$-solution to $\calM$, we will make use of Householder reflection.
The formulas below hold in any unital complex $*$-algebra $\calA$.
The Householder reflection $h_{+}\colon \mathsf{I}(\calA) \rightarrow \mathsf{P}(\calA)$ is a bijective correspondence between self-adjoint involutions
\[ \mathsf{I}(\calA) = \{A \in \calA \mid A^2 = 1_{\calA}, A = A^{*}\} \]
and projectors 
\[ \mathsf{P}(\calA) = \{E \in \calA \mid E^2 = E = E^{*}\} \]
of $\calA$ given by the expression $h_{+}(A) = \frac{1_{\calA} + A}{2}$.
Let $g\colon P(\calA) \rightarrow I(\calA)$ denote the inverse of $h_{+}$ which is defined by the expression $g(E) = 2E - 1_A$.

We enumerate some well-known properties of this reflection:
\begin{proposition}
\label{prop:householder}
Let $A_1,A_2, A \in I(\calA)$, then:
\begin{enumerate}[label=(\roman*)]
    \item \label{item:householder-commute} $A_1,A_2$ commute iff $h_+(A_1),h_+(A_2)$ commute.
    \item \label{item:householder-complement} The complementary projections $h_+(A)$ and $h_-(A):=1-h_+(A)$ satisfy $Ah_\pm(A)=\pm h_\pm(A)$.
\end{enumerate}    
\end{proposition}
This reflection is extended to yield the isomorphism in the theorem below.
\begin{theorem} 
\label{thm:reduction}
Let $\calM$ be a binary LCS with nonempty equation supports and let $\calM_0$ be its homogenization. There is a canonical unital $*$-isomorphism
\[
  \calA\bigl(G^{or}_{\mathrm{col}}(X(\calM),X(\calM_0))\bigr)
  \cong \mathscr L(\calM).
\]
Consequently, the following are equivalent for $t\in\{loc,q,qc\}$:
\begin{enumerate}[label=(\roman*)]
    \item \label{item:reduction-iso} $X(\mathcal{M}) \cong^{or}_{t,col} X(\mathcal{M}_0)$ 
    \item \label{item:reduction-lcs} $\mathcal{M}$ has an $t$-operator solution 
\end{enumerate}
\end{theorem}
\begin{proof}
Throughout the proof, we denote the set of satisfying assignments for the equation $e_i$ in $\calM$ and $\calM_0$, respectively, as
\[ \Omega_i = \{\alpha \colon \Vars(e_i) \rightarrow \mathbb{Z}_2 \mid \sum \alpha(x_j) = b_i \} \text{, and} \quad \Omega^0_i = \{\beta \colon \Vars(e_i) \rightarrow \mathbb{Z}_2 \mid \sum \beta(x_j) = 0 \} \]
Write $\calA=\calA(G^{or}_{\mathrm{col}}(X(\calM),X(\calM_0)))$, and let $u$ be its universal vertex magic unitary. By Theorem~\ref{thm:orac-game-algebra} and the color quotient, the entries of $u$ generate $\calA$ subject to adjacency preservation, edge commutation and the color condition.
The color class condition allows us to decompose $u$ into variable blocks $Q_j$ and equation blocks $W_i$.
The components of these blocks are indexed by the variable/equation vertices
\[ Q_j(s,r) = u_{v_{j,s},v_{j,r}} \quad W_i(\alpha,\beta) = u_{e_{i,\alpha},e_{i,\beta}}\]
for $s,r \in \{0,1\}$ and satisfying assignments $\alpha \in \Omega_i, \beta \in \Omega^0_i$.
Since each variable color class has two vertices, $Q_j$ has the form
\[
\begin{pmatrix}
    E_j & 1_{\calA} - E_j \\
    1_{\calA} - E_j & E_j
\end{pmatrix}
\]
Define $\rho$ on the generators of $\mathscr L(\calM)$ by $\rho(z_j)=2E_j-1_{\calA}$. These are self-adjoint involutions. To see that $\rho$ extends to a unital $*$-homomorphism $\mathscr L(\calM)\to\calA$, it remains to verify the other two relations.
To prove $\rho(z_j)$ satisfies equation~\eqref{eq:operator-sol-comm} and~\eqref{eq:operator-sol-prod}, we fix an $x_j \in \Vars(e_i)$ and consider the adjacency equation $(v_{j,s},e_{i,\beta})$ \begin{equation}
\label{eq:adjacency}
\sum_{\substack{\alpha \in \Omega_i \\ \alpha(x_j) = s}} W_i(\alpha,\beta) = Q_j(s,\beta(x_j))
\end{equation}
Consider the case of the all zeros assignment $\mathbf{0}_i \in \Omega^0_i$, the projectors $E_{i,\alpha} = W_i(\alpha,\mathbf{0}_i)$ are a column of $W_i$ and thus are pairwise orthogonal and sum to $1$.
Specialising equation~\eqref{eq:adjacency} to $\beta = \mathbf{0}_i$ yields
\[ E_j = \sum_{\alpha(x_j) = 0} E_{i,\alpha}, \quad 1 - E_j = \sum_{\alpha(x_j) = 1} E_{i,\alpha}. \]
Thus, from the definition of $\rho$ and the above equation we can conclude 
\begin{equation}
\label{eq:zvar-in-alpha}
\rho(z_j) = \sum_{\alpha \in \Omega_i} (-1)^{\alpha(x_j)} E_{i,\alpha}
\end{equation}
By equation~\eqref{eq:zvar-in-alpha}, if $x_j,x_k \in \Vars(e_i)$, then $\rho(z_j)$ and $\rho(z_k)$ are linear combinations of the same orthogonal family $\{E_{i,\alpha}\}_{\alpha \in \Omega_i}$.
These elements therefore commute.
Moreover, by taking the product of $\rho(z_j)$ for $x_j \in \Vars(e_i)$ and using equation~\eqref{eq:zvar-in-alpha}, we obtain that equation~\eqref{eq:operator-sol-prod} holds
\[ \prod_{x_j \in \Vars(e_i)} \rho(z_j) = \sum_{\alpha \in \Omega_i} \left(\prod_{x_j \in \Vars(e_i)} (-1)^{\alpha(x_j)}\right) E_{i,\alpha} = \sum_{\alpha \in \Omega_i} (-1)^{\sum_{x_j \in \Vars(e_i)} \alpha(x_j)} E_{i,\alpha} = (-1)^{b_i} 1. \]
For the reverse homomorphism $\sigma:\calA\to\mathscr L(\calM)$, we construct a matrix $u$ in $\mathscr L(\calM)$ to serve as the image of the universal vertex magic unitary. Put
\[
 V_j(s)=\frac{1+(-1)^s z_j}{2},\qquad s\in\mathbb Z_2.
\]
Similarly, given an assignment $\gamma\colon \Vars(e_i) \rightarrow \mathbb{Z}_2$, we can form the projector 
\[
    E_i(\gamma) = \prod_{x_j \in \Vars(e_i)} V_j(\gamma(x_j))
\]
Using these projectors, we define the entries of $u$ on the variable and equation color class blocks as
\[ u_{v_{j,s},v_{j,r}} = V_j(s+r), \quad u_{e_{i,\alpha},e_{i,\beta}} = E_i(\alpha + \beta) \]
For the anchor class blocks, $u_{a_v,a_v} = u_{a_e,a_e} = 1$.
Every other entry in $u$ is $0$ guaranteeing the color class condition is satisfied.

To verify that $u$ is magic, we check blockwise. 
For the variable block $x_j$, since $V_j(0) + V_j(1) = 1$, we can conclude that the variable blocks are magic.

The $V_j(s)$ for variables in $e_i$ commute. Thus the $E_i(\gamma)$ are pairwise orthogonal projections as $\gamma$ ranges over all assignments, and sum to $1$ by expanding $\prod_{x_j\in\Vars(e_i)}(V_j(0)+V_j(1))$. Moreover,
\[
 (-1)^{b_i}E_i(\gamma)
 =\Bigl(\prod_{x_j\in\Vars(e_i)}z_j\Bigr)E_i(\gamma)
 =(-1)^{\sum_{x_j\in\Vars(e_i)}\gamma(x_j)}E_i(\gamma).
\]
Hence $E_i(\gamma)=0$ for $\gamma\notin\Omega_i$, and $\sum_{\gamma\in\Omega_i}E_i(\gamma)=1$.
For fixed $\alpha \in \Omega_i$, the map $\beta \mapsto \alpha + \beta$ is a bijection from $\Omega^0_i$ to $\Omega_i$. 
Similarly, for fixed $\beta \in \Omega^0_i$, the map $\alpha \mapsto \alpha + \beta$ is a permutation of $\Omega_i$. 
Therefore, every row and column of equation block $E_i$ involves the same pairwise orthogonal set of projectors in different orders. 
Since these projectors partition $1$, each equation block is magic.
Finally the anchor vertices are the singleton blocks $1_{\calA}$, and so are obviously magic.

To verify that $u$ satisfies the commutation relations, we note that by construction every edge joining an equation vertex $e_{i,\gamma}$ to a variable vertex $v_{j,s}$ arises from the fact that $x_j \in \Vars(e_i)$. 
The definition of $E_i(\gamma)$ is a product of $V_j(s)$ for $x_j \in \Vars(e_i)$ and $s \in \mathbb{Z}_2$. 
Both of these projectors are polynomials from the same commuting family of involutions $\{z_j \mid x_j \in \Vars(e_i)\}$.
By Proposition~\ref{prop:householder}~\ref{item:householder-commute}, $u_{e_{i,\alpha},e_{i,\beta}} = E_i(\alpha + \beta)$ and $u_{v_{j,s},v_{j,r}} = V_j(s + r)$ commute.
Finally, for the edges joining the vertices to an anchor vertex, we note that the identity $1 = u_{a_{v},a_{v}} = u_{a_{e},a_{e}}$ commutes with all projectors.

To verify that $u$ satisfies $A_{X(\calM)}u = uA_{X(\calM_0)}$, we need to show that for every pair $x,y \in X(\calM)$ and $x',y' \in X(\calM_0)$, $u_{x,x'}u_{y,y'}$ is zero whenever $\rel(x,y) \not= \rel(x',y')$.
For testing (in)equality, due to the color class condition and anchor vertices being in singleton color classes, 
the only interesting case we have to consider is where $x,y,x',y'$ are all in the same variable or equation block.
Since each variable block $V_j$ is defined using a pair of orthogonal projectors $V_j(0), V_j(1)$, we observe that if $s + r \not= s' + r'$ in $\mathbb{Z}_2$, then $u_{v_{j,s},v_{j,r}}u_{v_{j,s'},v_{j,r'}} = V_j(s + r)V_j(s' + r') = 0$.
Similar reasoning applies for each equation block $E_i$ because the family of projectors $\{E_i(\gamma) \mid \gamma\colon \Vars(e_i) \rightarrow \mathbb{Z}_2\}$ is pairwise orthogonal. 
For testing adjacency, we first consider edges joining vertices with variable color $x_j$ with vertices with equation color $e_i$ such that $x_j \in \Vars(e_i)$.

In this case, the corresponding product is $u_{xx'}u_{yy'} = u_{v_{j,s}v_{j,r}}u_{e_{i,\alpha}e_{i,\beta}} = E_i(\alpha + \beta)V_j(s + r)$.
By definition $E_i(\alpha + \beta)$ contains the factor $V_j(\alpha(x_j) + \beta(x_j))$. 
As all factors commute and $V_j(0)V_j(1) = 0$, we obtain 
\[
    E_i(\alpha + \beta)V_j(s + r) = \begin{cases}
    E_i(\alpha + \beta), & \alpha(x_j) + \beta(x_j) = s + r, \\
    0, & \alpha(x_j) + \beta(x_j) \not= s + r.
    \end{cases}
\]
All additions are in $\mathbb{Z}_2$, so
\[ \alpha(x_j) + \beta(x_j) = s + r \Leftrightarrow (\alpha(x_j) = s \Leftrightarrow \beta(x_j) = r) \]
The two equations $\alpha(x_j) = s$ and $\beta(x_j) = r$ are precisely the adjacency conditions in the construction of $X(\calM)$ and $X(\calM_0)$, respectively. 
Therefore, we see that adjacency mismatch forces the product 
$E_i(\alpha + \beta)V_j(s + r)$ to be $0$.
Finally, we consider the adjacency between an anchor vertex and another vertex.
For instance, if $y$ and $y'$ have the same color, then they either both adjacent to $a_v$ (thus, non-adjacent to $a_e$) or adjacent to $a_e$ (thus, non adjacent to $a_v$).
Consequently, 
$u_{a_*,a_*}u_{y,y'} = u_{y,y'}$, so 
\[ \rel_{X(\calM)}(a_*,y) \not= \rel_{X(\calM_0)}(a_*,y') \Rightarrow c(y) \not= c(y') \Rightarrow u_{y,y'} = 0\]
where $a_* \in \{a_v,a_e\}$ and $c$ is the color class function.
The preceding checks define $\sigma$ by universality. Since $2V_j(0)-1=z_j$, we have $\sigma\rho=\mathrm{id}$. For the other composite, return to the universal blocks $Q_j,W_i$ in $\calA$. We have $\rho(V_j(t))=Q_j(t,0)$, and for any fixed $\beta\in\Omega_i^0$, equation~\eqref{eq:adjacency} gives
\[
 Q_j(t,0)=
 \sum_{\substack{\delta\in\Omega_i\\\delta(x_j)=t+\beta(x_j)}}W_i(\delta,\beta).
\]
Taking $t=\alpha(x_j)+\beta(x_j)$ in each factor and multiplying over $x_j\in\Vars(e_i)$ leaves precisely $W_i(\alpha,\beta)$ by orthogonality in the $\beta$-column. Thus $\rho\sigma$ fixes the equation blocks. It fixes the variable blocks by their displayed $2\times2$ form and the singleton anchors by unitality. These blocks generate $\calA$, proving the isomorphism.

For the theorem statement in terms of perfect colored strategies, apply Theorem~\ref{thm:game-algebra-strategies} to the colored game. 
For $loc$ and $q$, characters and finite-dimensional representations transport across the isomorphism. 
For $qc$, we use a similar argument to the one in~\cite{CleveLiuSlofstra}.
Let $G$ be the solution group, with central involution $J$ and row relations $\prod_{x_j\in\Vars(e_i)}g_j=J^{b_i}$. Its presentation gives $\mathscr L(\calM)=\mathbb C[G]/\langle J+1\rangle\cong p\mathbb C[G]$, where $p=(1-J)/2$. A nonzero operator solution sends $J$ to $-I$, so $J\ne1$. The canonical group trace then has $\tau(p)=1/2$ and $2\tau$ is a tracial state on the corner $pC^*_r(G)p$. The resulting unital map from $\mathscr L(\calM)$ into this corner gives a perfect colored $qc$-strategy. Conversely, a tracial witness gives a nonzero Hilbert-space representation by GNS. 
\end{proof}
The graphs $X(\calM)$ we constructed from binary linear constraint systems $\calM$ are vertex colored. 
The following lemma show that we can remove vertex colors without loss of generality. 
This color removal lemma exploits the fact that oracularized quantum isomorphism preserves and reflects the degree of vertices.
A similar decoloring was described in~\cite{vanDobbendeBruynRobersonSchmidt}, but this was not precisely suitable for our purposes. 

Let $X,Y$ be colored graphs with color classes $\{0,\dots,r-1\}$ and same number $N$ of vertices.
For a vertex $v$ in either $V(X)$ or $V(Y)$ of color $c$, add 
\[
    L_c=(c+1)(N+1)
\]
new private vertices adjacent to $v$. 
Denote the uncolored graphs we obtain from this process as $\widehat{X},\widehat{Y}$.
\begin{lemma}
\label{lem:uncolor}
For $t \in \{loc,q,qc\}$, $X \cong^{or}_{t,col} Y$ iff $\widehat{X}\cong^{or}_{t} \widehat{Y}$.
\end{lemma}
\begin{proof}
$\Leftarrow$ Suppose $u$ is the magic unitary with entries from a unital $C^*$-algebra $\calA$ witnessing that $\widehat{X}\cong^{or}_{t} \widehat{Y}$, we will show that the block matrix of $o$ of $u$ obtained by restricting to the vertices of $X,Y$ in $\widehat{X},\widehat{Y}$ is a magic unitary witnessing that $X \cong^{or}_{t,col} Y$.
As the construction suggests, the color classes of the colored graphs $X,Y$ were encoded by expanding the degrees of vertices by a specified amount for each color class.

Thus, we first claim that if $\deg_{\widehat{X}}(v) \not= \deg_{\widehat{Y}}(w)$, then $u_{vw} = 0$. Observe that we can recover the degree $\deg_{\widehat{X}}(v)$ of a vertex $v \in X$ by looking at the $v$-th component of the vector $A_{\widehat{X}}\mathbf{1}$ where $\mathbf{1}$ is the all-ones column vector. 
The following matrix calculation involves entries from the C*-algebra $\calA$ where we abuse notation by identifying scalars $z \in \mathbb{C}$ with the identity $1_{A} \in \calA$ scaled by $z$: 
\[
    \deg_{\widehat{X}} = A_{\widehat{X}}\mathbf{1} 
    = A_{\widehat{X}}u\mathbf{1} 
    = uA_{\widehat{Y}}\mathbf{1}
    = u\deg_{\widehat{Y}} 
\]
Unpacking the above equation at the $v$-th component for $v \in \widehat{X}$ yields
\[ \deg_{\widehat{X}}(v) = \sum_{y \in V(\widehat{Y})} u_{vy} \deg_{\widehat{Y}}(y) \]
Multiplying by $u_{vw}$ and using the row orthogonality of $u$:
\[ \deg_{\widehat{X}}(v)u_{vw} = \sum_{y \in V(\widehat{Y})} u_{vy} \deg_{\widehat{Y}}(y)u_{vw} = \sum_{y \in V(\widehat{Y})} \deg_{\widehat{Y}}(y) u_{vy}u_{vw} = \deg_{\widehat{Y}}(w)u_{vw}\]
Rearranging we obtain that $(\deg_{\widehat{X}}(v) - \deg_{\widehat{Y}}(w))u_{vw} = 0$, so if $\deg_{\widehat{X}}(v) \not= \deg_{\widehat{Y}}(w)$, then $u_{vw} = 0$ as desired for our claim.

By construction, if vertex $v$ has color $c$ in $X$ or $Y$, then its corresponding copy in $\widehat{X}$ or $\widehat{Y}$, respectively, has degree which is in the interval $[L_c,L_c + N - 1]$ and is greater than $1$.
Since these intervals are disjoint, old vertices $x \in X$ and $y \in Y$ with distinct colors have copies in $\widehat{X}$ and $\widehat{Y}$ with distinct degrees.
By the claim, $u_{x,y} = 0$, so the block $o$ of $u$ restricted to the old vertices is color-preserving.
Moreover, since each old vertex has degree $> 1$ and the new vertices have degree $= 1$, the entries in $u$ between new and old vertices are $0$.

Thus, the block matrix $o$ satisfies $A_{X}o = oA_{Y}$ by $A_{\widehat{X}}u = uA_{\widehat{Y}}$.
As the entries of matrix $o$ are the entries of $u$, $o$ satisfies the commutation relations because $u$ does.
Therefore, $o$ is a color-preserving magic unitary witnessing $X \cong^{or}_{t,col} Y$.

$\Rightarrow$ Suppose $u$ is a color-preserving magic unitary witnessing $X \cong^{or}_{t,col} Y$, we will extend this to a magic unitary $\widehat{u}$ that witnesses $\widehat{X}\cong^{or}_{t} \widehat{Y}$.
In order to do define this extension, for every vertex $v \in V(X) \sqcup V(Y)$ we label the copy of $v$ and its $L_c$ neighbors  as $(v,a)$ where $0 \leq a \leq L_c$. 
We identify the copy of $v$ with $(v,0)$.
The extension $\widehat{u}$ of $u$ is defined as:
\begin{equation}\label{eq:leafextension}
\widehat u_{(v,a),(w,d)}=
\begin{cases}
u_{vw},&c(v)=c(w) \text{ and } a = d\\
0,&\text{otherwise},
\end{cases}
\end{equation}
where $c\colon V(X) \sqcup V(Y) \rightarrow \{0,\dots,r-1\}$ is color class function.

We first verify that $A_{\widehat{X}} \widehat{u} = \widehat{u} A_{\widehat{Y}}$.
For $Z \in \{X,Y\}$, the construction of $\widehat{Z} \in \{\widehat{X},\widehat{Y}\}$ allows us to write the adjacency $A_{\widehat{Z}}$ in block matrix form as
\[
A_{\widehat Z}=
\begin{pmatrix}
A_Z & R_Z\\
R_Z^{\mathsf T} & 0
\end{pmatrix}.
\]
where $A_Z$ is the adjacency matrix of $Z \in \{X,Y\}$, $R_Z$ expresses the edges connecting an old vertex to its new private vertices, and the block $0$ expresses there are no edges between the private vertices. 
We can similarly write $\widehat{u}$ in block matrix form as
\[
\widehat{u} =
\begin{pmatrix}
u & 0\\
0 & l
\end{pmatrix}.
\]
where $l$ has entries determined by equation~\eqref{eq:leafextension}
for $a,d > 0$.
Thus, using these block forms, demonstrating that $A_{\widehat{X}} \widehat{u} = \widehat{u} A_{\widehat{Y}}$ amounts to showing that $A_X u = u A_Y$, $R_{X}l = uR_{Y}$ and $R_X^{\mathsf T}u = lR_Y^{\mathsf T}$. 
The first equation $A_X u = u A_Y$ is the hypothesis that $u$ witnesses that $X \cong^{or}_{t,col} Y$.
The other two equations express preserving the adjacency between old vertices and their new private vertices.
We can verify that the matrix equation holds $R_{X}l = uR_{Y}$ entry-wise, noting that by equation~\eqref{eq:leafextension}, only terms where $a = d$ contribute: 
\[
(R_Xl)_{(v,0),(w,d)}
=\sum_a l_{(v,a),(w,d)}
=u_{vw}
=(uR_Y)_{(v,0),(w,d)}.
\]
and similarly for establishing  $R_X^{\mathsf T}u = lR_Y^{\mathsf T}$.

We next verify that $\widehat{u}$ is in fact magic by showing that the row and columns sum to $1$.
From the block matrix form of $\widehat{u}$ and the fact that $u$ is magic, we only have to check the rows and columns of $l$.

For the rows of $l$, fix $(v,a)$ where $v \in V(X)$ and $1 \leq a \leq L_c$, and consider the sum: 
\[
	\sum_{w \in V(Y)} \sum_{d = 1}^{L_{c(w)}} \widehat{u}_{(v,a),(w,d)} \sum_{\substack{w \in V(Y) \\ c(v) = c(w)}} u_{vw} = 1
\]
Similar reasoning applies to show the columns of $l$ sum to the identity.

Finally, we verify that $\widehat{u}$ satisfy the commutation relations. For adjacency between vertices in the original graph, the entries $\widehat{u}$ commute because $u$ satisfies the commutation relations. 
For the adjacency between $(v,0)$ and private vertex $(v,a)$, the entries $\widehat{u}_{(v,0),(w,0)}$ and $\widehat{u}_{(v,a),(z,a)}$ by equation~\ref{eq:leafextension} reduce to $u_{vw}$ and $u_{vz}$ which commute because they belong the same row of $u$.
Therefore, $\widehat{u}$ is a magic unitary witnessing $\widehat{X}\cong^{or}_{t} \widehat{Y}$.
\end{proof}
For $t \in \{loc,q,qc\}$, we combine Theorem~\ref{thm:reduction} and Lemma~\ref{lem:uncolor} to obtain our desired reduction from $t$-operator solutions of binary LCS systems $\mathcal{M}$ to deciding $\cong^{or}_{t}$ on graphs:
\begin{equation}\label{eq:lcsreduction}
\begin{split}
\cal{M} \text{ has a $t$-operator solution} 
&\ \Longleftrightarrow\ 
X(\calM) \cong^{or}_{t,col} X(\calM_0)\\
&\ \Longleftrightarrow\ 
\widehat{X(\calM)} \cong^{or}_{t} \widehat{X(\calM_0)} \\
\end{split}
\end{equation}

\begin{remark}
\label{rem:bipartite-conn}
For every binary LCS $\calM$, we observe that by construction, the equation assignment vertices $e_{i,\alpha}$ and variable bit vertices $v_{j,s}$ bipartition the colored graph $X(\calM)$.
Anchor vertices $a_e,a_v$ add one additional vertex to each part of the bipartition and guarantee that $X(\calM)$ is connected.
The color removal process merely adds private vertices maintaining the bipartition and preserving connectivity, so $\widehat{X(\calM)}$ is also bipartite and connected.
\end{remark}

We use the reduction from equation~\eqref{eq:lcsreduction} to obtain that for all $t \in \{q,qc\}$, the relation $\cong^{or}_{t}$ is undecidable.
\begin{theorem}
\label{thm:undecidable}
For $t \in \{q,qc\}$, there is no algorithm to decide for input graphs $X$,$Y$ if $X\cong^{or}_{t}Y$.
In particular, undecidability still holds when restricting to connected bipartite graphs $X,Y$.
\end{theorem}
\begin{proof}
Suppose for the contradiction there exists an algorithm to decide any $X \cong^{or}_{t} Y$ for any pair of input graphs and $t \in \{q,qc\}$. 
In particular, if we take a binary LCS $\mathcal{M}$, we can enumerate each local assignment to form the colored graphs $X(\calM)$, $X(\calM_0)$, and then apply the color removal construction to obtain the graphs $\widehat{X(\calM)}, \widehat{X(\calM_0)}$.
This process is computable, so given an algorithm deciding $\cong^{or}_{t}$, we can compute if $\widehat{X(\calM)} \cong^{or}_{t} \widehat{X(\calM_0)}$ holds. 
By the bi-implication \eqref{eq:lcsreduction}, we have constructed an algorithm for deciding if $\calM$ has a $t$-operator solution. 
Contradiction, the problem of deciding if $\calM$ has $q$-operator solution is undecidable by \cite[Corollary~4]{SlofstraClosed}; and the problem of deciding if $\calM$ has a $qc$-operator solution is undecidable by \cite[Corollary~3.3]{SlofstraEmbedding}.

As observed in Remark~\ref{rem:bipartite-conn}, the graphs $\widehat{X(\calM)}$ and $\widehat{X(\calM_0)}$ are bipartite and connected, so undecidablity still holds when inputs are restricted to the class of connected bipartite graphs.
\end{proof}

\subsection{No-go homomorphism counting for tensor-product framework}
Recall that for a class of graphs $\mathcal{F}$, we  denote the homomorphism indistinguishability relation as $\equiv_{\mathcal{F}}$.
For graphs of the same order, \cref{thm:main-result-informal} identifies oracularized $qc$-isomorphism with $\equiv_{\mathsf{STRING}}$, with equal edge counts required for the game.
This refines the previous result of~\cite{MancinskaRoberson} that $\cong_{qc}$ is precisely $\equiv_{\mathcal{F}}$ for the class $\mathcal{F}$ of planar graphs. 
In this section, we consider refining these results from the commuting operator framework to the tensor-product framework.
By Theorem~\ref{thm:existence-of-oracularized-strategies}, this is equivalent to requiring witnesses to the non-local isomorphism game to be operators in \emph{finite-dimensional} Hilbert spaces. 
We demonstrate as a corollary of Theorem~\ref{thm:undecidable} that there can be no recursively-enumerable classes $\mathcal{F}$ which similarly capture quantum isomorphism in the tensor product framework both in the oracular and non-oracular settings.
\begin{lemma}
\label{lem:re-class-hom-core}
If $\mathcal{F}$ is a recursively-enumerable, i.e\ $\mathcal{F} \in \RE$, class of graphs, then the class of pairs $(G,H)$ such that $G \equiv_{\mathcal{F}} H$ is $\coRE$.
\end{lemma}
\begin{proof}
Since $\mathcal{F}$ is $\RE$, we can enumerate all pairs of graphs $(G,H)$ such that $G \not\equiv_{\mathcal{F}} H$ by running the enumeration of $F \in \mathcal{F}$. At each step counting the number of homomorphisms $F \rightarrow G$ and $F \rightarrow H$. 
We then halt and accept at the first instance $F$ in which these counts differ.
Thus, $G \not\equiv_{\mathcal{F}} H$ is $\RE$, so $G \equiv_{\mathcal{F}} H$ is $\coRE$.
\end{proof}

\begin{corollary}
\label{cor:no-go-hom-counting}
Neither $\cong^{or}_{q}$ nor $\cong_{q}$ are the homomorphism indistinguishability relation $\equiv_{\mathcal{F}}$ for any $\RE$ class $\mathcal{F}$ of graphs.
\end{corollary}
\begin{proof}
Suppose for contradiction, $\cong^{or}_{q}$ is captured by $\equiv_{\mathcal{F}}$ for some $\RE$ class of graphs $\mathcal{F}$.
By \cref{thm:game-algebra-strategies}, the relation $\cong^{or}_{q}$ is equivalent to checking the existence of a finite-dimensional representation of the game algebra. 
Hence, for each dimension $d \in \mathbb{N}$, this amounts to checking that a set of $d \times d$ matrix equations (some involving Hermitian adjoint) have a common solution over $\mathbb{C}$.
We can expand these matrix equations into equations on the real and imaginary parts of individual elements.
By the Tarski-Seidenberg theorem, we have an algorithm to verify that these equations have a solution over $\mathbb{R}$.
Looping through each dimension $d \in \mathbb{N}$ and running this algorithm demonstrates that $\cong^{or}_{q}$ is in $\RE$.
If $\cong^{or}_{q}$ was captured by $\equiv_{\mathcal{F}}$ for some $\RE$ class of graphs $\mathcal{F}$, then by Lemma~\ref{lem:re-class-hom-core}, $\cong^{or}_{q}$ would be $\coRE$ and $\RE$, i.e.\ decidable.
Contradiction, by Theorem~\ref{thm:undecidable}, $\cong^{or}_{q}$ is undecidable. 
A similar argument demonstrates that $\cong_{q}$ is in $\RE$, so combined with Lemma~\ref{lem:re-class-hom-core} we obtain a contradiction with \cite[Corollary 6.5]{AtseriasMancinksaEtAl} demonstrating that $\cong_{q}$ is undecidable.
\end{proof}

Observe that the proof of Corollary~\ref{cor:no-go-hom-counting} crucially relies on the characterisation of $\cong^{or}_{q}$ and $\cong_{q}$ in terms of finite-dimensional representations as in \cref{thm:game-algebra-strategies}. 
This enables recursively enumerating through each finite dimension and checking each possible solution in that dimension.
As $\cong^{or}_{qc}$ and $\cong_{qc}$ allow for representations in arbitrary (possibly infinite dimensional) Hilbert spaces this argument does not apply, and so we do not get a contradiction with their homomorphism counting characterisations.

\section{Strict separations between quantum isomorphism relaxations}
\label{sec:separations}

This paper has discussed four different quantum relaxations of isomorphism organised along two axes, oracularized vs. non-oracularized, and commuting vs. tensor product framework.
From the definitions of these relaxations, we can almost immediately conclude the following diagram of non-strict inclusions.

\begin{equation}
\label{eq:inclusions}
\begin{array}{ccccc}
\cong
& \subseteq
& \cong_q^{\mathrm{or}}
& \subseteq
& \cong_{qc}^{\mathrm{or}}
\\[4pt]
&& \big\downarrow{\scriptstyle\subseteq}
&& \big\downarrow{\scriptstyle\subseteq}
\\[4pt]
&& \cong_q
& \subseteq
& \cong_{qc}
\end{array}
\end{equation}

In this section, we prove the strictness of all the inclusions in~\eqref{eq:inclusions} by applying the homomorphism characterisation from section~\ref{sec:homstring} and the reduction from section~\ref{sec:reduction}.
As corollary of these separations, we are also able to conclude that $\cong^{or}_{qc}$ is not closed under edge complements.

We begin by noting that a consequence of~\cref{thm:stringcategory} is that oracularized $qc$ isomorphism is not equivalent to $qc$ isomorphism:

\begin{corollary}
    \label{cor:ora-qc-iso-from-qc-iso}
    There is a pair of graphs $X, Y$ such that $X \cong_{qc} Y$, but $X \not \cong_{qc}^{or} Y$.
\end{corollary}
\begin{proof}
    Roberson proved that planar graphs are homomorphism distinguishing closed~\cite[arXiv version, Theorem~8.3]{roberson2026oddomorphisms}. See also~\cite[p.~127]{Seppelt2024homomorphism}. Hence, $\cong_{\calP}$ and $\cong_{\STRING}$ are distinct homomorphism indistinguishability relations. Since $\calP \subseteq \STRING$, it follows that there is a pair of graphs $X, Y$ such that $X\cong_{\calP} Y$, but $X \not \cong_{\STRING} Y$. The result now follows from the homomorphism indistinguishability characterizations of oracularized qc isomorphism and qc isomorphism.
\end{proof}

The preceding argument is non-constructive, but an explicit separating
pair can be obtained from the $24$-vertex quantum-isomorphic graphs
constructed by Atserias et al. from the Mermin--Peres magic square
\cite[Theorem~6.3 and Figures~1--2]{AtseriasMancinksaEtAl}.
We consider the \emph{complements} of their graphs, which have a
particularly simple obstruction to oracularized quantum isomorphism.

Let $\Omega=[3]\times[3]$ and let
\[
 R_i=\{(i,1),(i,2),(i,3)\},\qquad
 C_j=\{(1,j),(2,j),(3,j)\},\qquad
 \mathcal D=\{R_1,R_2,R_3,C_1,C_2,C_3\}.
\]
For $\varepsilon\in\{0,1\}$, set
\[
 b_\varepsilon(D)=
 \begin{cases}
 \varepsilon,&D=C_3,\\
 0,&D\ne C_3.
 \end{cases}
\]
Define the graph $X_\varepsilon$ by
\[
 V(X_\varepsilon)=
 \left\{(D,a)\ \middle|\
 D\in\mathcal D,\ a:D\to\mathbb Z_2,\
 \sum_{v\in D}a(v)=b_\varepsilon(D)\right\},
\]
with adjacency given by
\[
 (D,a)\sim_{X_\varepsilon}(E,c)
 \quad\Longleftrightarrow\quad
 D\ne E\ \text{ and }\ a|_{D\cap E}=c|_{D\cap E}.
\]
Each context has four admissible assignments, so both graphs have
$24$ vertices. These are precisely the complements of the two
magic-square graphs of Atserias et al.: their original graphs join
inconsistent local assignments, whereas $X_\varepsilon$ joins
assignments belonging to distinct contexts that agree on their overlap.

\begin{proposition}\label{prop:magic-square-oracularized-separation}
    The graphs $X_0,X_1$ satisfy
    \[
       X_0\cong_q X_1
       \qquad\text{and}\qquad
       X_0\not\cong_{qc}^{or}X_1.
    \]
\end{proposition}
\begin{proof}
    Atserias et al. proved that the original magic-square graphs
    are quantum isomorphic in the finite-dimensional tensor-product
    model~\cite[Theorem~6.3]{AtseriasMancinksaEtAl}.
    Quantum isomorphism is preserved under taking complements:
    if a magic unitary $u$ satisfies $A_Gu=uA_H$, then it also
    intertwines the complement adjacency matrices
    $J-I-A_G$ and $J-I-A_H$, since $Ju=uJ=J$.
    Thus $X_0\cong_q X_1$.

    Since $K_6$ is a string graph, our homomorphism-count
    characterization shows that it suffices to prove
    \[
       |\Hom(K_6,X_0)|>0
       \qquad\text{and}\qquad
       |\Hom(K_6,X_1)|=0.
    \]
    For $X_0$, choose the zero assignment on each of the six
    contexts. These six vertices are pairwise adjacent and hence
    define a homomorphism $K_6\to X_0$.

    Conversely, suppose that $K_6\to X_1$.
    As $X_1$ is loopless, this homomorphism is injective.
    Vertices belonging to the same context are non-adjacent, so
    the resulting $6$-clique contains exactly one vertex from
    each of the six contexts. Their assignments agree on
    intersections and hence determine a global assignment
    $a:\Omega\to\mathbb Z_2$ satisfying all six parity equations.
    Summing the three row equations gives
    $\sum_{v\in\Omega}a(v)=0$, whereas summing the three
    column equations gives $\sum_{v\in\Omega}a(v)=1$.
    This contradiction shows that $\Hom(K_6,X_1)=\varnothing$.
    Therefore $X_0\not\equiv_{\STRING}X_1$, and the
    string-graph characterization yields
    $X_0\not\cong_{qc}^{or}X_1$.
\end{proof}

\begin{corollary}\label{cor:strict-oracularized-vs-ordinary}
    The following inclusions are strict:
    \[
       \cong_q^{or}\ \subsetneq\ \cong_q,
       \qquad
       \cong_{qc}^{or}\ \subsetneq\ \cong_{qc}.
    \]
\end{corollary}
\begin{proof}
    Restricting an oracularized strategy to vertex questions
    gives an ordinary strategy in the same model, so both
    inclusions hold. The graphs $X_0,X_1$ from
    \cref{prop:magic-square-oracularized-separation} witness
    strictness: they are ordinarily $q$-isomorphic (hence also
    ordinarily $qc$-isomorphic), but not oracularized
    $qc$-isomorphic (hence not oracularized $q$-isomorphic).
\end{proof}

Next using~\eqref{eq:lcsreduction}, we can extend the separations of $t$-operator solutions of binary LCS games where $t \in \{loc,q,qc\}$ to separations of perfect winning strategies in the non-local oracularized isomorphism game $\cong^{or}_{t}$.

\begin{corollary}\label{cor:ora-qiso-iso-separation}
We obtain the following seperations:
\begin{enumerate}[label=(\roman*)]
    \item \label{item:oc-q-from-loc} There exist graphs $X,Y$ such that $X \cong^{or}_{q} Y$, but $X \not\cong Y$.
    \item \label{item:oc-q-from-qc} There exist graphs $X,Y$ such that $X \cong^{or}_{qc} Y$ and $X \not\cong^{or}_{q} Y$.
\end{enumerate}
\end{corollary}
\begin{proof}
For item~\ref{item:oc-q-from-loc}, the Peres-Mermin Magic Square~\cite{Mermin,Peres} is the most well-known example of a binary LCS $\calM$ which separates classical solutions from $q$-operator (and consequently, $qc$-operator solutions).
Thus, applying~\eqref{eq:lcsreduction} to the magic square equations yields the desired pair of graphs.
For item~\ref{item:oc-q-from-qc}, Slofstra~\cite[Corollary 3.2]{SlofstraEmbedding} constructs a binary LCS which has perfect $qc$-operator solution, but no $q$-operator solution.
This example binary LCS is not of a reasonable size to display informatively; it was constructed from a representation of an HNN extension of Higman's group times $\mathbb{Z}_2$.
Thus, applying~\eqref{eq:lcsreduction} to Slofstra's construction yields the desired pair of graphs.
\end{proof}

The string-graph characterization also gives a separation under taking complements.
\begin{corollary}
    There exists a pair of graphs $X, Y$ such that $X \cong_{qc}^{or} Y$, but $\overline{X} \not \cong_{qc}^{or} \overline{Y}$.
\end{corollary}
\begin{proof}
    Let $\overline{\STRING}$ denote the homomorphism distinguishing closure of $\STRING$. If $\overline{\STRING}$ were minor-closed, it would contain all finite simple graphs since it contains every complete graph. By Lov\'asz's theorem and the string-graph characterization, this would imply that $\cong_{qc}^{or}$ coincides with isomorphism, contrary to~\cref{cor:ora-qiso-iso-separation}. Seppelt's equivalence between complement preservation and minor-closedness of the homomorphism distinguishing closure therefore gives the result~\cite[Theorem~9]{seppelt2023}.
\end{proof}

\printbibliography

\textbf{AI methodology statement}
OpenAI’s ChatGPT was used during the development of this work to explore mathematical formulations, propose and examine candidate proof strategies, and assist in preparing preliminary research notes. In particular, its use included substantive mathematical assistance beyond language refinement. However, both the technical content and the presentation of the proofs and theorem statements was significantly refined by the authors. The authors take full responsibility for the correctness of the mathematical claims, the accuracy of references, and the final content of the manuscript.

\end{document}

%% file: figures/string_networks.tex
\begin{tikzpicture}[x=1cm,y=1cm,
    every node/.style={font=\small},
    box/.style={draw=black!25,line width=.5pt},
    first set/.style={draw=networkblue,line width=1.25pt},
    second set/.style={draw=networkred,line width=1.25pt}]
    \definecolor{networkblue}{rgb}{0.294,0.302,0.882}
    \definecolor{networkred}{rgb}{0.863,0.078,0.235}

    \begin{scope}
        \draw[box] (0,0) rectangle (1.2,2.25);
        \draw[box] (1.6,0) rectangle (2.8,2.25);
        \draw[first set] (.6,0)--(.6,2.25);
        \draw[first set] (2.2,1)--(2.2,2.25);
        \node[text=networkblue] at (.28,1.3) {$R_a$};
        \node[text=networkblue] at (2.52,1.65) {$R_a$};
        \node[below] at (.6,0) {$a$};
        \node[above] at (.6,2.25) {$a$};
        \node[above] at (2.2,2.25) {$a$};
        \node at (1.4,-.65) {(i) $\boldsymbol{I},\ \boldsymbol{\eta}$};
    \end{scope}

    \begin{scope}[shift={(4.2,0)}]
        \draw[box] (0,0) rectangle (2.8,2.25);
        \draw[first set] (.6,0)--(1.4,1)--(1.4,2.25);
        \draw[first set] (2.2,0)--(1.4,1);
        \node[text=networkblue] at (.65,1.65) {$R_a$};
        \node[below] at (.6,0) {$a$};
        \node[below] at (2.2,0) {$a$};
        \node[above] at (1.4,2.25) {$a$};
        \node at (1.4,-.65) {(ii) $\boldsymbol{m}$};
    \end{scope}

    \begin{scope}[shift={(8.4,0)}]
        \draw[box] (0,0) rectangle (2.8,2.25);
        \draw[second set] (1.4,0)--(1.4,1.125);
        \draw[first set] (1.4,1.125)--(1.4,2.25);
        \node[text=networkred] at (.9,.55) {$R_b$};
        \node[text=networkblue] at (1.9,1.7) {$R_a$};
        \node[below] at (1.4,0) {$b$};
        \node[above] at (1.4,2.25) {$a$};
        \node at (1.4,-.65) {(iii) $\boldsymbol{A}$};
    \end{scope}

    \begin{scope}[shift={(12.6,0)}]
        \draw[box] (0,0) rectangle (2.8,2.25);
        \draw[second set] (.6,0)--(2.2,2.25);
        \draw[first set] (2.2,0)--(.6,2.25);
        \node[text=networkred] at (.65,.75) {$R_b$};
        \node[text=networkblue] at (2.15,.75) {$R_a$};
        \node[below] at (.6,0) {$b$};
        \node[below] at (2.2,0) {$a$};
        \node[above] at (.6,2.25) {$a$};
        \node[above] at (2.2,2.25) {$b$};
        \node at (1.4,-.65) {(iv) $\boldsymbol{E}$};
    \end{scope}
\end{tikzpicture}

%% file: figures/string_k33.tex
\begin{tikzpicture}[x=.9cm,y=.9cm,
    every node/.style={font=\small},
    box/.style={draw=black!25,line width=.5pt},
    first class/.style={draw=kthreeblue,line width=1.25pt},
    second class/.style={draw=kthreered,line width=1.25pt}]
    \definecolor{kthreeblue}{rgb}{0.294,0.302,0.882}
    \definecolor{kthreered}{rgb}{0.863,0.078,0.235}

    \foreach \panel/\xshift in {0/0,1/8.2} {
    \begin{scope}[shift={(\xshift,0)}]
        \def\crosslift{0}
        \ifnum\panel=0
            \def\crosslift{.0625}
            \tikzset{
                first class/.append style={label wire},
                second class/.append style={label wire}}
        \fi
        \foreach \x in {0,.8,1.6,2.4,3.2,4} {
            \draw[box] (\x-.25,0) rectangle (\x+.25,.5);
            \draw[box] (\x-.25,4.8) rectangle (\x+.25,5.3);
        }
        \foreach \y in {.9,3.9} {
            \draw[box] (1.4,\y) rectangle (2.6,\y+.5);
        }
        \foreach \y in {1.65,3.15} {
            \foreach \x in {.8,2.4} {
                \draw[box] (\x-.2,\y) rectangle (\x+1,\y+.5);
            }
        }
        \foreach \x in {0,1.6,3.2} {
            \draw[box] (\x-.2,2.4) rectangle (\x+1,2.9);
        }

        \draw[first class] (0,.2)--(0,2.4+\crosslift)--(.8,2.9)
            --(.8,3.15+\crosslift)--(1.6,3.65)
            --(1.6,3.9+\crosslift)--(2.4,4.4)--(2.4,5.1);
        \draw[first class] (.8,.2)--(.8,1.65+\crosslift)--(1.6,2.15)
            --(1.6,2.4+\crosslift)--(2.4,2.9)
            --(2.4,3.15+\crosslift)--(3.2,3.65)--(3.2,5.1);
        \draw[first class] (1.6,.2)--(1.6,.9+\crosslift)--(2.4,1.4)
            --(2.4,1.65+\crosslift)--(3.2,2.15)
            --(3.2,2.4+\crosslift)--(4,2.9)--(4,5.1);

        \draw[second class] (2.4,.2)--(2.4,.9+\crosslift)--(1.6,1.4)
            --(1.6,1.65+\crosslift)--(.8,2.15)
            --(.8,2.4+\crosslift)--(0,2.9)--(0,5.1);
        \draw[second class] (3.2,.2)--(3.2,1.65+\crosslift)--(2.4,2.15)
            --(2.4,2.4+\crosslift)--(1.6,2.9)
            --(1.6,3.15+\crosslift)--(.8,3.65)--(.8,5.1);
        \draw[second class] (4,.2)--(4,2.4+\crosslift)--(3.2,2.9)
            --(3.2,3.15+\crosslift)--(2.4,3.65)
            --(2.4,3.9+\crosslift)--(1.6,4.4)--(1.6,5.1);

        \ifnum\panel=0
            \foreach \x in {0,.8,1.6} {
                \fill[kthreeblue] (\x,.2) circle[radius=1.4pt];
                \fill[kthreered] (\x,5.1) circle[radius=1.4pt];
            }
            \foreach \x in {2.4,3.2,4} {
                \fill[kthreered] (\x,.2) circle[radius=1.4pt];
                \fill[kthreeblue] (\x,5.1) circle[radius=1.4pt];
            }
            \foreach \x/\y in {1.6/.9,.8/1.65,2.4/1.65,
                    0/2.4,1.6/2.4,3.2/2.4,.8/3.15,2.4/3.15,1.6/3.9} {
                \draw[graph edge]
                    (\x+.16,\y+.15)--(\x+.64,\y+.15);
                \fill[kthreeblue] (\x+.16,\y+.15) circle[radius=1.4pt];
                \fill[kthreered] (\x+.64,\y+.15) circle[radius=1.4pt];
            }
        \fi

        \foreach \i/\x in {1/0,2/.8,3/1.6} {
            \node[below,text=kthreeblue] at (\x,-.1) {$a_{\i}$};
            \node[above,text=kthreered] at (\x,5.4) {$b_{\i}$};
        }
        \foreach \i/\x in {1/2.4,2/3.2,3/4} {
            \node[below,text=kthreered] at (\x,-.1) {$b_{\i}$};
            \node[above,text=kthreeblue] at (\x,5.4) {$a_{\i}$};
        }
        \ifnum\panel=0
            \node[anchor=west] at (4.5,.25) {$\boldsymbol{\eta}^{\otimes6}$};
            \node[anchor=west] at (4.5,1.15) {$\boldsymbol{X}$};
            \node[anchor=west] at (4.5,1.9) {$\boldsymbol{Y}$};
            \node[anchor=west] at (4.5,2.65) {$\boldsymbol{E}^{\otimes3}$};
            \node[anchor=west] at (4.5,3.4) {$\boldsymbol{Y}$};
            \node[anchor=west] at (4.5,4.15) {$\boldsymbol{X}$};
            \node[anchor=west] at (4.5,5.05)
                {$(\boldsymbol{\eta}^*)^{\otimes6}$};
            \node at (2,-.9) {(a) Bilabelled composition};
        \else
            \node at (2,-.9) {(b) String representation};
        \fi
    \end{scope}
    }

    \draw[->,draw=black!55,line width=.7pt] (6.4,2.65)--(7.3,2.65);
\end{tikzpicture}

%% file: figures/string_sweep.tex
\begin{tikzpicture}[x=.85cm,y=.68cm,
    every node/.style={font=\small},
    level/.style={draw=black!22,densely dashed,line width=.45pt},
    box/.style={draw=black!35,line width=.5pt},
    blue string/.style={draw=sweepblue,line width=1.25pt},
    red string/.style={draw=sweepred,line width=1.25pt},
    blue wire/.style={draw=sweepblue,label wire},
    red wire/.style={draw=sweepred,label wire}]
    \definecolor{sweepblue}{rgb}{0.294,0.302,0.882}
    \definecolor{sweepred}{rgb}{0.863,0.078,0.235}
    \pgfmathsetmacro{\firstcross}{17/6}
    \pgfmathsetmacro{\secondcross}{187/47}

    \begin{scope}
        \foreach \y in {-.45,.5,1.5,2.4,3.4,4.5,5.5,6.5,7.45} {
            \draw[level] (-.75,\y)--(4.4,\y);
        }
        \draw[blue string] (0,0)--(1,6)--(3,1)--(4,7);
        \draw[red string] (-.5,2)--(3,5);
        \node[anchor=west,text=sweepblue] at (4.12,7) {$\gamma_a$};
        \node[anchor=east,text=sweepred] at (2.8,5.2) {$\gamma_b$};
        \draw[->,draw=black!60,line width=.7pt] (-1.2,.1)--(-1.2,7.1);
        \node[rotate=90,text=black!70] at (-1.55,3.6) {sweep};
        \node at (1.8,-1) {(a) String representation};
    \end{scope}

    \draw[->,draw=black!55,line width=.7pt] (5.2,3.5)--(6.1,3.5);

    \begin{scope}[shift={(7.2,0)}]
        \foreach \y in {-.45,.5,1.5,2.4,3.4,4.5,5.5,6.5,7.45} {
            \draw[level] (-.45,\y)--(3.45,\y);
        }
        \draw[box] (.75,-.25) rectangle (1.25,.25);
        \draw[box] (-.25,1.75) rectangle (.25,2.25);
        \draw[box] (1.75,4.75) rectangle (2.25,5.25);
        \draw[box] (2.75,6.75) rectangle (3.25,7.25);
        \draw[box] (1.75,.75) rectangle (3.25,1.25);
        \draw[box] (-.25,5.75) rectangle (1.25,6.25);
        \draw[box] (-.2,\firstcross-.28) rectangle (1.2,\firstcross+.28);
        \draw[box] (.8,\secondcross-.28) rectangle (2.2,\secondcross+.28);

        \draw[blue wire] (1,0)--(1,\firstcross-.21)
            --(0,\firstcross+.28)--(0,5.75)--(.5,6);
        \draw[blue wire] (2.5,1)--(2,1.25)--(2,\secondcross-.21)
            --(1,\secondcross+.28)--(1,5.75)--(.5,6);
        \draw[blue wire] (2.5,1)--(3,1.25)--(3,7);
        \draw[red wire] (0,2)--(0,\firstcross-.21)
            --(1,\firstcross+.28)--(1,\secondcross-.21)
            --(2,\secondcross+.28)--(2,5);

        \foreach \x/\y in {1/0,2.5/1,.5/6,3/7} {
            \fill[sweepblue] (\x,\y) circle[radius=1.4pt];
        }
        \foreach \x/\y in {0/2,2/5} {
            \fill[sweepred] (\x,\y) circle[radius=1.4pt];
        }
        \foreach \x/\y in {0/\firstcross,1/\secondcross} {
            \draw[graph edge]
                (\x+.2,\y-.112)--(\x+.8,\y-.112);
            \fill[sweepred] (\x+.2,\y-.112) circle[radius=1.4pt];
            \fill[sweepblue] (\x+.8,\y-.112) circle[radius=1.4pt];
        }

        \node[anchor=west] at (3.75,0)
            {$\boldsymbol{D}_1=\boldsymbol{\eta}$};
        \node[anchor=west] at (3.75,1)
            {$\boldsymbol{D}_2=\boldsymbol{I}\otimes\boldsymbol{c}$};
        \node[anchor=west] at (3.75,2)
            {$\boldsymbol{D}_3=\boldsymbol{\eta}\otimes\boldsymbol{I}^{\otimes3}$};
        \node[anchor=west] at (3.75,\firstcross)
            {$\boldsymbol{D}_4=\boldsymbol{E}\otimes\boldsymbol{I}^{\otimes2}$};
        \node[anchor=west] at (3.75,\secondcross)
            {$\boldsymbol{D}_5=\boldsymbol{I}\otimes\boldsymbol{E}\otimes\boldsymbol{I}$};
        \node[anchor=west] at (3.75,5)
            {$\boldsymbol{D}_6=\boldsymbol{I}^{\otimes2}\otimes\boldsymbol{\eta}^*\otimes\boldsymbol{I}$};
        \node[anchor=west] at (3.75,6)
            {$\boldsymbol{D}_7=\boldsymbol{c}^*\otimes\boldsymbol{I}$};
        \node[anchor=west] at (3.75,7)
            {$\boldsymbol{D}_8=\boldsymbol{\eta}^*$};
        \node at (1.5,-1) {(b) Bilabelled composition};
    \end{scope}
\end{tikzpicture}